%% file: main.tex
\documentclass[twocolumn,longbib,amsmath,floatfix]{aastex701}
\usepackage{booktabs}
\usepackage{tabularx}
\usepackage{array}
\usepackage{capt-of}
\usepackage{adjustbox}
\makeatletter
\let\switch@array\relax
\let\aasModernEndTabular\endtabular
\makeatother
\graphicspath{{figures/}}
\shorttitle{Comparative Geophysical Modeling of Rocky Exoplanets}
\shortauthors{Hart}

\newcommand{\Sp}{S_{P}}
\newcommand{\Rmp}{R_{\rm mp}}
\newcommand{\Ratm}{R_{\rm atm}}
\newcommand{\Ssh}{S_{\rm sh}}
\newcommand{\xiatm}{\xi_{\rm atm}}
\newcommand{\fsh}{f_{\rm sh}}
\newcommand{\fopen}{f_{\rm open}}
\newcommand{\fclosed}{f_{\rm closed}}
\newcommand{\Pmag}{P_{\rm mag}}
\newcommand{\Pext}{P_{\rm ext}}
\newcommand{\Pcrit}{P_{\rm ext,crit}}
\begin{document}

\title{First-Order Geophysical Modeling of Core Size, Mantle Lithology, and Magnetospheric Shielding for Selected Rocky Exoplanets}

\correspondingauthor{Roger M. Hart}
\author[orcid=0000-0002-2945-5530,gname=Roger,sname=Hart]{Roger M. Hart}
\affiliation{Department of Physics and Engineering, Community College of Rhode Island, Lincoln, RI 02865, USA}
\email[show]{Rmhart1@ccri.edu}

\begin{abstract} Terrestrial exoplanets are exciting cases of geophysical modeling, primarily for their aspects of being fringe cases and for habitability. A rocky planet's ability to hold the stellar wind away from its atmosphere depends partly on the size of its metallic core. Assuming an active dynamo, I tested how core size affects whether a rocky planet's magnetic field holds the stellar wind outside its atmosphere. I compared seven interior models for nine exoplanets using 20,000 paired Monte Carlo draws per planet. , and I analyzed eight comparison cases and five Solar System bodies separately. These are first-order estimates, meant as a starting point for fuller modeling of planetary interiors (e.g., models based on the Preliminary Reference Earth Model, PREM) and magnetospheres (e.g., the Space Weather Modeling Framework, SWMF). Requiring dry iron--nickel mass balance lowered core mass fractions from 0.400--0.517 to 0.166--0.202, while all nine mantles were peridotite. The smaller cores weakened the modeled fields, so fewer draws cleared an atmospheric boundary at two planetary radii. For the two largest super-Earths in the sample, 55 Cancri e and LHS 1140 b, clearance fell from 66.1\% to 26.4\% and from 55.1\% to 17.3\%, respectively. Holding the thermodynamic shell factor fixed, changed the dipole scaling with core radius from $M \propto R_c^{11/3}$ to $M \propto R_c^{3}$. This lowered clearance further for both planets, to 16.9\% and 11.3\%, but raised it for planets with smaller cores, such as TRAPPIST-1e (0.4\% to 2.3\%). Stellar wind pressure contributed the most uncertainty among the baseline inputs. Cutting the dipole to one-tenth strength lowered clearance even for Kepler-442b, which had the largest nominal margin, from 99.5\% to 34.1\%. Clearing this modeling boundary really only shows what exoplanet to examine further, because this modeling does not show significant chance of atmospheric survival through geological time or planetary habitability, which also depend on many other factors, such as geology, escape velocity, and volatile supply.\end{abstract}


\section{Introduction}
Terrestrial exoplanets provide an interesting setting for modeling geophysical parameters and the examination of habitability, with their surface geology and interiors largely unknown or inferred weakly from from incomplete observational constraints. Planetary mass and radius constrain mean density however bulk density is an incomplete story with exoplanets having very different proportions of metal, silicate, and volatile materials but can occupy overlapping regions of mass–radius space \citep[e.g.,][]{Seager2007,SotinJacksonSeager2010,ZengSasselov2013,VanHoolst2019}. Variations in metallic core fraction, silicate mantle composition, internal pressure, oxidation state, light element content, and low-mass volatile layers result in many interior geophysical conditions for the same exoplanet of interest \citep[e.g.,][]{Unterborn2016,Suissa2018,Baumeister2025}. Although planetary mass and radius constrain plausible geophysical models, more comprehensive modeling is needed to characterize habitability, which is geologically complex \citep{Kasting1993HZ,Kopparapu2013HZ,Kopparapu2013Erratum,Kopparapu2014HZ}. For example, habitable-zone placement and equilibrium temperature constrain the incident radiative environment and provide useful first-order metrics for broad planetary characterization, which can be useful in considering further exploratory work on the specific exoplanet. This first pass however, does not singularly establish whether a terrestrial planet can retain an atmosphere, sustain long-lived surface or subsurface aqueous environments, or maintain persistent chemical disequilibria necessary for astrobiology. Finer-scale modeling of habitablity depends on many factors, including but certainly not limited to, the initial volatile inventory, atmospheric com- position, surface gravity, impact history, mantle melting and outgassing, crustal sequestration, surface–interior exchange, and the cumulative efficiency of atmospheric loss \citep[e.g.,][]{Gillmann2024,RodriguezMozos2025}. Star-planet interactions also play a role, for example, parameters such as atmospheric reservoirs through upper-atmospheric heating, ionization, photochemistry, and thermal and nonthermal escape \citep[e.g.,][]{Kubyshkina2026UpperAtmosphere,Segura2026} can influence a terrestrial planet’s surface habitability, but not its subsurface. Habitability is an interacting stellar and geophysical process, including exchange among the atmosphere, crust, mantle, and core, rather than as the product of any single observed or modeled parameter \citep{Kopparapu2020Habitability,Spohn2026}.
Many studies have examined habitability of rocky exoplanets with different focus parameters, for example, it has been shown that orbital, compositional, and climate screening cannot establish sustained surface habitability \citep{Barnes2015HITE,Hill2023HZCatalog,Jiang2024}. Further, stellar properties thought to be favorable can be misleading, such as temperately irradiated M-dwarf planets can face enhanced XUV and particle exposure \citep{Ribas2016Proxima,Kubyshkina2026UpperAtmosphere,Segura2026} and variable dynamic, thermal, and magnetic wind pressures \citep{Vidotto2013,Garraffo2016,Garraffo2017,Garraffo2022}. Complicating matters further, atmospheric composition, structure, extent, and planetary and stellar magnetic geometry mediate stellar forcing \citep{GarciaSage2017,Dong2018TRAPPIST,Lee2021ProximaExosphere,VanLooveren2024}, while pre-main-sequence water loss can deplete volatile inventories \citep{LugerBarnes2015}, critical for astrobiological needs. 

Planetary magnetic fields, linking star-planet interactions \citep{Brain2024}, scale approximately with the cube root of buoyancy flux \citep{OlsonChristensen2006} and the convective power mainly affects magnetic field strength, while rotation helps control the structure of the field \citep{Christensen2010}. The upper-bound estimates of magnetic field strength, however, do not predict how a planet's magnetic field changes over geological time \citep{LopezMorales2012,McIntyre2019} and a strong magnetic field also does not always protect a planet's atmosphere or surface more effectively, nor increase its habitability \citep[e.g.,][]{Gillmann2024,RodriguezMozos2025,Segura2026}. A stronger field can, for example, intercept more solar-wind power and, in some cases, increase atmospheric escape through the polar regions \citep{Gunell2018,BlackmanTarduno2018}. Planets without an internally generated dynamo can also form induced magnetic barriers that block or slow the solar wind \citep{Brain2024}. 

Bulk planetary compositions can effect magnetic fields, and stellar chemical abundances, particularly Fe--Mg--Si, provide the initial constraints on rocky-planet compositions used in interior models and therefore influence inferred surface composition \citep{Unterborn2016,HinkelUnterborn2018,PutirkaRarick2019}. The differences among stellar abundance measurements and analysis methods \citep{Hinkel2014,Hinkel2016Comparison} and the effects of planet formation and differentiation \citep{Dorn2017AbundanceProxies,Baumeister2025} provide guardrails on how directly stellar abundances can be used to infer overall planetary composition.  Other key factors include mantle processes that influence volatile cycling and planetary heat loss \citep{Gillmann2024,Baumeister2025}, core--mantle heat transfer that helps control dynamo-sustaining convection \citep{Stevenson2003,Gaidos2010,Laneuville2020,Brain2024}, and planetary thermal and orbital evolution that affects dynamo longevity \citep{DriscollOlson2011,Zuluaga2013,DriscollBarnes2015}, while Earth-based PREM models have been extended to estimate magnetic properties for both dry and water-rich planetary interiors \citep[e.g.,][]{RodriguezMozosMoya2022}. In this analysis, I assume that each rocky planet maintains an active dynamo with a specified amount of convective power, use these assumptions to estimate magnetic dipole strengths relative to Earth under several scenarios relevant to geophysical habitability \citep{OlsonChristensen2006,Christensen2010,Lherm2026}, and then estimate the magnetopause standoff distance, $\Rmp$, by balancing the planet's magnetic pressure against the external pressure of the stellar environment.

To determine if the modeled magnetopause extends beyond the assumed atmospheric boundary, I define

\begin{equation}
S_{\mathrm{sh}}=\frac{\Rmp}{\Ratm}>1,
\end{equation}

where $\Ratm$ is the assumed atmospheric interaction radius.  A value greater than one shows that the modeled magnetopause lies outside this adopted atmospheric boundary. This is a first-order attempt to determine if the atmosphere is retained, but doesn't consider magnetic reconnection, particle precipitation, or atmospheric escape \citep{NicholsMilan2016,McIntyre2019,Brain2024}. It is also important to note that the outer edge of atmospheres are not just measures of atmospheric size \citep{Kubyshkina2026UpperAtmosphere} and more work is needed on published atmospheric models as these modeles do not currently provide a single, consistently defined atmospheric boundary across the planetary bodies, and this limits uniform comparative evaluation of atmospheric extent and magnetic standoff among planets \citep{Kubyshkina2018HD219134,Kubyshkina2019Kepler11,Lee2021ProximaExosphere,VanLooveren2024}.

Magnetic fields may help protect rocky exoplanets from stellar winds, but estimates of their strength and size depend on uncertain assumptions about planetary interiors and how magnetic fields are generated. This work compares a basic model of planetary interiors, magnetic fields, and stellar winds  with a model that uses dry-rock chemistry and mass balance to estimate core composition. I filtered and selected interesting rocky exoplanets and Solar System bodies used for modeling, with $\tau$~Ceti~e is included as a control for the modeling framework \citep{Feng2017,Figueira2025}, and considered the Kepler-11 planets being representatives of a more volatile-rich conditions beyond predominantly rocky planets \citep{Lissauer2013,Kubyshkina2019Kepler11}.

Planetary magnetism comparisons have been worked on previously, \citet[e.g.,][]{Zuluaga2013}, and the present study extends this type of comparison. This work explores how different, but reasonable, assumptions affect the estimated magnetic interactions, with geophysical compositional controls. This study compares two magnetic scaling laws, ($\mathcal{M}\propto R_c^{11/3}$) and ($\mathcal{M}\propto R_c^3$), using 20,000 paired Monte Carlo calculations across seven structural models for nine rocky-planet cases, separate controls, and five Solar System references. Here I expand on prior work showing that magnetic shielding depends on model assumptions, which can influence a rocky planets' surface habitability. 

\section{Materials and Methods}
\subsection{Computational Framework and Geophysical Assumptions}

This work on how geophysical and compositional assumptions influence estimates of magnetic shielding and their implications for rocky-planet habitability leverages previous work on planetary magnetism \citep[e.g.,][]{BlackmanTarduno2018,Brain2024,Christensen2010,Gillmann2024,Gunell2018,LopezMorales2012,McIntyre2019,OlsonChristensen2006,RodriguezMozos2025,Segura2026,Zuluaga2013}, specifically by comparing two magnetic-moment scaling laws ($\mathcal{M}\propto R_c^{11/3}$ and $\mathcal{M}\propto R_c^3$), built upon geochemical and geophysical assumptions. This work uses a Python/NumPy computations, derived from available astronomical observations to estimate planetary bulk composition, interior structure, magnetic-field strength, and dayside magnetopause pressure balance. With seven interior models being compared the baseline (L0), preserving the original planetary composition and interior assumptions; the mass-conserving geochemistry--core model (C1), calculating core and mantle compositions through Fe--Ni mass balance; three intermediate models (P1--P3), examining source-data associations, sampling assumptions, and fixed versus variable core mass fractions (CMF); and two sensitivity models (C2--C3), assessing how variations in Fe partitioning affect planetary core composition, core size, and magnetic-field estimates. Then this is expanded to "geomagnetic" modeling using a common normalized dynamo-scaling framework \citep{ChristensenAubert2006,Christensen2009Flux}, where the magnetic calculations assumes a convecting, electrically conducting core, an active dynamo, and a dipole component in the generated field.

The factorial matrix spans object, structural branch, field law, external-dipole amplitude, and atmospheric boundary; ensembles remain separate and unweighted.

Table~\ref{tab:integrated-compact} summarizes the primary results. Tables~\ref{tab:model-space}, \ref{tab:master-sample}, \ref{tab:composition-integrated}, \ref{tab:capacity-integrated}, and \ref{tab:clearance-integrated} summarize model space, sample provenance, composition, core/field quantities, and clearance. Figures~\ref{fig:integrated-domain}, \ref{fig:integrated-capacity}, \ref{fig:integrated-pressure}, \ref{fig:integrated-atmosphere}, and \ref{fig:integrated-contrasts} show domain, capacity, pressure, boundary, and factorial contrasts.

\subsection{Planetary Sample and Input Conditions}

I leverage literature and the NASA Exoplanet Archive \citep{Akeson2013,NASAArchive2026}, with five cohorts and nine primary rocky/maximum-rocky endmembers being 55 Cancri e, HD~219134 b/c, Kepler-442b, LHS~1140~b, Proxima Centauri~b, and TRAPPIST-1e/f/g. Kepler-442b has an inferred mass \citep{Torres2015}; Proxima b has a radial-velocity minimum mass and inferred radius \citep{AngladaEscude2016}. I chose LHS~1140~b as a maximum-rocky endmember even though there is some evidence favoring substantial volatiles/water \citep{Cadieux2024,Damiano2024}. HD~219134 b/c uses the revised asteroseismic solution \citep{Li2025}; TRAPPIST-1e/f/g use \citet{Agol2021} and Kepler-11 b--g test potentially misleading magnetic-pressure results from applying rocky interiors to volatile-rich planets \citep{Lissauer2013,Kubyshkina2019Kepler11}. For the $\tau$ Ceti candidates \citep{Feng2017}, the observations by Echelle SPectrograph for Rocky Exoplanets and Stable Spectroscopic Observations (ESPRESSO) does not support the detectable $3.93M_\oplus$, 162-day signal; the 636-day candidate remains below detection limits \citep{Figueira2025}. These modeled exoplanets from this system are more speculative, but I still included them in the modeling work. And I anchor this modeling via Solar System planets, because that magnetic work I am more familiar with geophysically, as is the community, and also we have overwhelmingly more data from our near-space neighbors. Earth, Venus, Mars, Mercury, and Ganymede provide this terrestrial empirical magnetic-state check on my modeling and are excluded from stellar-composition rankings, which I think is reasonable since we have reliable geochemistry from these rocky planets. One thing to note here and will be noted elsewhere in this work is that there is geochemical diversity and heterogenety in terrestrial planets. Abundance inputs are somewhat diverse, these include data from Hypatia stellar abundances \citep{Hinkel2014,Hinkel2016Comparison}, incomplete or inconclusive external compilations, assigned scaled-solar compositions, and Solar System placeholders. When going through I determined that I would use scaled-solar assignments to preserve the adopted metallicity while assuming solar Fe/Mg/Si ratios. 

\subsection{Baseline Interior Structure and Bulk Silicate Composition (L0)}

Bulk density \citep{Seager2007,SotinJacksonSeager2010,Unterborn2016}
\begin{equation}
\rho_p=\rho_\oplus\frac{M_p/M_\oplus}{(R_p/R_\oplus)^3}
\label{eq:density}
\end{equation}
Core mass fraction (CMF) is fixed when scaling from source $M_{p,{\rm src}}$ and $R_{c,{\rm src}}$ \citep{SotinJacksonSeager2010,Unterborn2016,Baumeister2025}.
\begin{equation}
R_{c,0}=R_{c,{\rm src}}
\left(\frac{M_p}{M_{p,{\rm src}}}\right)^{1/3}
\label{eq:rcdet}
\end{equation}
Equation~(\ref{eq:rcdet}) rescales the source core radius at fixed CMF.

For $\alpha_{\rm Fe}$, define core Fe fraction \citep{Dorn2017AbundanceProxies,HinkelUnterborn2018,PutirkaRarick2019}
\begin{equation}
f_{\rm Fe}^{\rm core}=\frac{M_{\rm Fe,core}}{M_{\rm Fe,bulk}},
\label{eq:fecore}
\end{equation}
and bulk silicate planet (BSP) Fe fraction \citep{Dorn2017AbundanceProxies,HinkelUnterborn2018,PutirkaRarick2019}
\begin{equation}
\alpha_{\rm Fe}^{\rm BSP}=\frac{M_{\rm Fe,BSP}}{M_{\rm Fe,bulk}}.
\label{eq:feBSP}
\end{equation}
Fe closure \citep{Dorn2017AbundanceProxies,HinkelUnterborn2018,PutirkaRarick2019}
\begin{equation}
f_{\rm Fe}^{\rm core}+\alpha_{\rm Fe}^{\rm BSP}=1,
\qquad 0\le f_{\rm Fe}^{\rm core},\alpha_{\rm Fe}^{\rm BSP}\le1.
\label{eq:feclosure}
\end{equation}
Raw values in $[0,1]$ set $f_{\rm Fe}^{\rm core}$ and $\alpha_{\rm Fe}^{\rm BSP}=1-f_{\rm Fe}^{\rm core}$. Mask both otherwise. Lithology ratio \citep{PutirkaRarick2019}
\begin{equation}
R_{\rm lith}=\frac{{\rm FeO}+{\rm MgO}}{{\rm SiO_2}}.
\label{eq:rlith}
\end{equation}
Classes are quartz-normative pyroxenite ($R_{\rm lith}<0.62$), pyroxenite ($0.62\le R_{\rm lith}<0.85$), peridotite ($0.85\le R_{\rm lith}<1.8$), and magnesiowuestite-normative peridotite ($R_{\rm lith}\ge1.8$) \citep{PutirkaRarick2019}.

Si-normalized abundances proxy bulk chemistry \citep{Hinkel2014,Hinkel2016Comparison,Dorn2017AbundanceProxies,HinkelUnterborn2018}.

For element $i$, $d_i=[i/{\rm H}]$ denotes stellar abundance, $\epsilon_{i,\odot}$ solar log abundance, and $a_i$ molar mass.
\begin{equation}
 \begin{aligned}
 n_i&=10^{d_i+\epsilon_{i,\odot}-d_{\rm Si}-\epsilon_{{\rm Si},\odot}},\\
 c_i&=\frac{a_i n_i}{\sum_j a_j n_j},\qquad \sum_i c_i=1.
 \end{aligned}
 \label{eq:repair-cations}
\end{equation}
Cation fractions $c_i$ exclude oxygen. Uniform $d_i$ shifts cancel in Equation~(\ref{eq:repair-cations}).

Cation-concentration ratios
\begin{equation}
 q_i^{\rm cat}=\frac{b_i/t_{\rm cat}}{c_i},
 \qquad i\in\{{\rm Fe,Ni}\},
 \label{eq:repair-qcat}
\end{equation}
BSP masses $b_i$ (cation $i$) and $t_{\rm cat}=\sum_i b_i$ are per unit initial bulk cation mass. C1 uses $q_{\rm Fe}^{\rm cat}=0.494$ and $q_{\rm Ni}^{\rm cat}=0.08$. Core--mantle boundary (CMB) heat-flux multiplier is $q_f$.

\begin{equation}
 t_{\rm cat}=\frac{\sum_{i\notin\{{\rm Fe,Ni}\}}c_i}
 {1-q_{\rm Fe}^{\rm cat}c_{\rm Fe}-q_{\rm Ni}^{\rm cat}c_{\rm Ni}},
 \label{eq:repair-tcat}
\end{equation}
\begin{equation}
 \begin{aligned}
 b_{\rm Fe}&=t_{\rm cat}q_{\rm Fe}^{\rm cat}c_{\rm Fe},&
 k_{\rm Fe}&=c_{\rm Fe}-b_{\rm Fe},\\
 b_{\rm Ni}&=t_{\rm cat}q_{\rm Ni}^{\rm cat}c_{\rm Ni},&
 k_{\rm Ni}&=c_{\rm Ni}-b_{\rm Ni},
 \end{aligned}
 \label{eq:repair-partition}
\end{equation}
Core mass $k_i$ is for cation $i$. Other cations have $b_i=c_i$. Reject negative masses or nonpositive denominators in Equation~(\ref{eq:repair-tcat}).

\begin{equation}
 \begin{aligned}
 o_i&=\frac{b_i}{a_i}\nu_i a_{\rm O},\qquad O=\sum_i o_i,\\
 m_{\rm BP}&=1+O,\qquad m_{\rm BSP}=t_{\rm cat}+O.
 \end{aligned}
 \label{eq:repair-oxygen}
\end{equation}
$\nu_i$ is O per cation for FeO, Na$_2$O, MgO, MnO, Al$_2$O$_3$, SiO$_2$, CaO, NiO, TiO$_2$, Cr$_2$O$_3$, and K$_2$O. The oxide denominator includes MnO and K$_2$O.

C1 core mass fraction and core Fe mass fraction
\begin{equation}
 {\rm CMF}_{\rm C1}=\frac{k_{\rm Fe}+k_{\rm Ni}}{1+O},
 \qquad X_{\rm Fe,core}=\frac{k_{\rm Fe}}{k_{\rm Fe}+k_{\rm Ni}},
 \label{eq:repair-cmf}
\end{equation}
The bulk and BSP Fe fractions are $X_{\rm Fe,BP}=c_{\rm Fe}/(1+O)$ and $X_{\rm Fe,BSP}=b_{\rm Fe}/(t_{\rm cat}+O)$.
\begin{equation}
 X_{\rm Fe,BP}={\rm CMF}_{\rm C1}X_{\rm Fe,core}
 +(1-{\rm CMF}_{\rm C1})X_{\rm Fe,BSP}.
 \label{eq:repair-feclosure}
\end{equation}
Core and BSP Fe shares are $1-t_{\rm cat}q_{\rm Fe}^{\rm cat}$ and $t_{\rm cat}q_{\rm Fe}^{\rm cat}$, respectively. Oxide weight percentages are
\begin{equation}
 w_i^{\rm oxide}=100\frac{b_i+o_i}{t_{\rm cat}+O},
 \qquad \sum_i w_i^{\rm oxide}=100.
 \label{eq:repair-oxides}
\end{equation}
Apply Equation~(\ref{eq:rlith}) to oxide weight percent \citep{PutirkaRarick2019}. Retain residual FeO.

P1--P3 pair planet mass $M_j$, core mass $K_j$, and core radius $R_{c,j}$, with ``Fe in Core kg'' giving total core mass.
\begin{equation}
 f_j=K_j/M_j,\qquad \rho_{c,j}=\frac{K_j}{(4\pi/3)R_{c,j}^{3}}.
 \label{eq:repair-sourcepair}
\end{equation}
Equal-weight host means of $f_j$ and $f_j/\rho_{c,j}$ give $f_{\rm P}=\langle f_j\rangle$ and $\rho_{c,\rm P}=f_{\rm P}/\langle f_j/\rho_{c,j}\rangle$.

C1 combines source density and CMF (Equation~(\ref{eq:repair-cmf})).
\begin{equation}
 R_{c,\rm C1}=\left(\frac{3\,{\rm CMF}_{\rm C1}M_p}
 {4\pi\rho_{c,\rm P}}\right)^{1/3}.
 \label{eq:repair-core-radius}
\end{equation}
\begin{equation}
 \begin{aligned}
 R_c&\propto({\rm CMF}M_p/\rho_c)^{1/3},\\
 \mathcal{M}&\propto R_c^{11/3}q_f^{1/3},\\
 B_{\rm surf}&\propto({\rm CMF}M_p/\rho_c)^{11/9}
                 q_f^{1/3}R_p^{-3},\\
 \Ssh&\propto({\rm CMF}M_p/\rho_c)^{11/27}
             q_f^{1/9}R_p^{-1}\Pext^{-1/6}\xiatm^{-1}.
 \end{aligned}
 \label{eq:repair-exponents}
\end{equation}

\subsection{Magnetic-Field Law A0 and Shared External-Pressure Modeling}

A0 proxies convective power by area at fixed flux (Section~\ref{sec:scaling-resolution-methods}) \citep{OlsonChristensen2006,Christensen2010}.
\begin{equation}
P_{\rm conv}=P_{{\rm conv},\oplus}
\left(\frac{R_c}{R_{c,\oplus}}\right)^2,
\label{eq:pconv}
\end{equation}
Area scaling $4\pi R_c^2q_{\rm CMB}$ sets the proxy $P_{\rm conv}$.
\begin{equation}
\frac{B_{\rm dip}}{B_{{\rm dip},\oplus}}=
\left(\frac{P_{\rm conv}}{P_{{\rm conv},\oplus}}\right)^{1/3},
\label{eq:bdip}
\end{equation}
\begin{equation}
\frac{\mathcal{M}}{\mathcal{M}_\oplus}=
\frac{B_{\rm dip}}{B_{{\rm dip},\oplus}}
\left(\frac{R_c}{R_{c,\oplus}}\right)^3.
\label{eq:mdip}
\end{equation}
$B_{\rm dip}$ is a plotting coordinate and dynamo shutoff sets $\mathcal M=0$ (Section~\ref{sec:scaling-resolution-methods}).

\subsubsection{Surface Field and Magnetic Pressure}

Equatorial surface field \citep{Stevenson2003,McIntyre2019,Brain2024}
\begin{equation}
B_{\rm surf}=31.2~\mu{\rm T}
\left(\frac{\mathcal{M}}{\mathcal{M}_\oplus}\right)
\left(\frac{R_\oplus}{R_p}\right)^3,
\label{eq:bsurf}
\end{equation}
and SI magnetic pressure \citep{NicholsMilan2016,Vidotto2019,Brain2024}
\begin{equation}
P_{\rm mag}=\frac{(B_{\rm surf}\times10^{-6}\ {\rm T}\,\mu{\rm T}^{-1})^2}{2\mu_0}.
\label{eq:pmag}
\end{equation}
At fixed dipole moment, $P_{\rm mag}\propto R_p^{-6}$.

\subsubsection{External Pressure and Magnetopause Standoff}

External pressure proxy \citep{Vidotto2013,NicholsMilan2016,Brain2024}
\begin{equation}
P_{\rm ext,0}=2.0\times10^{-9}\,{\rm Pa}\;W_\star
\left(\frac{1~{\rm AU}}{a}\right)^2,
\label{eq:pext}
\end{equation}
For G, K, M, and ultracool M hosts, $W_\star=1$, 2, 50, and 100, respectively, giving $P_{\rm ext,0}/P_{{\rm sw},\oplus}=W_\star/a^2$ ($a$ in AU). Adopt $0.1P_{\rm ext,0}$--$10P_{\rm ext,0}$, with terrestrial multiples $2\times10^3$--$2\times10^6$ for Proxima~b and $10^3$--$10^5$ for TRAPPIST-1e, f, and g \citep{Garraffo2016,Garraffo2017,Garraffo2022}.

Pressure ratio and balance score
\begin{equation}
E=\frac{P_{\rm ext,0}}{P_{\rm mag}},
\qquad
\log E=\log_{10}E.
\label{eq:exposure}
\end{equation}

\begin{equation}
\Sp=\frac{1}{1+E}
\label{eq:score}
\end{equation}
Ideal dipole standoff \citep{NicholsMilan2016,Vidotto2019,Brain2024}
\begin{equation}
\frac{\Rmp}{R_p}=E^{-1/6},
\label{eq:rmp}
\end{equation}
The magnetopause reaches the surface at $R_{\rm mp}/R_p\le1$.

\subsection{Explicit Energy-Flux Scaling and a Controlled Field-Law Comparison}
\label{sec:scaling-resolution-methods}

Equation~(\ref{eq:pconv}) proxies power. The energy-flux scaling uses advected heat and buoyancy flux \citep{ChristensenAubert2006}.
\begin{equation}
 \frac{B_{\rm rms}^2}{2\mu_0}
 =c_B f_{\rm ohm}\bar\rho_c^{1/3}(Fq_0)^{2/3},
 \label{eq:available-flux}
\end{equation}
$B_{\rm rms}$ is internal rms field, $f_{\rm ohm}$ ohmic fraction, $\bar\rho_c$ dynamo density, $q_0$ effective convected flux (W~m$^{-2}$), and $F$ the thermodynamic shell factor \citep{Christensen2009Flux}. Normalization cancels $c_B$ and energy density $\bar\rho_c^{1/3}(Fq_0)^{2/3}$ is in kg~m$^{-1}$~s$^{-2}$.

The core dipole fraction is $d=B_{{\rm dip},c}/B_{\rm rms}$ and the potential-field continuation gives $B_{\rm surf}=d B_{\rm rms}(R_c/R_p)^3$. Normalize with $r=R_c/R_{c,\rm ref}$, $u=R_p/R_\oplus$, and $q_f=q_0/q_{0,\rm ref}$.
\begin{equation}
 \begin{aligned}
 \frac{B_{\rm surf}}{B_{\rm surf,ref}}
 &=r^3u^{-3}q_f^{1/3}
 \frac{d}{d_{\rm ref}}
 \left(\frac{f_{\rm ohm}}{f_{\rm ohm,ref}}\right)^{1/2}\\
 &\quad\times\left(\frac{\bar\rho_c}{\bar\rho_{c,\rm ref}}\right)^{1/6}
 \left(\frac{F}{F_{\rm ref}}\right)^{1/3}.
 \end{aligned}
 \label{eq:normalized-flux-dipole}
\end{equation}
It is well known that magnetic field ratios, dynamo operation, and rotation-dependent dipole dominance require independent constraints \citep{Christensen2010}.

Relating $Q_{\rm CMB}=4\pi R_c^2q_{\rm CMB}$ to $q_0$, $F$, and buoyancy requires separating conductive and compositional contributions \citep{ChristensenAubert2006} and sample conditional ratios $q_f$ with unspecified absolute $q_0$. Homologous shells give $F=C_{\rm sh}\alpha g_cR_c/c_p$, with profile factor $C_{\rm sh}$, thermal expansivity $\alpha$, and specific heat $c_p$ \citep{Christensen2009Flux}. A0 fixes relative inner-core radius, profiles, $\alpha/c_p$, and density, with $g_c=(4\pi/3)G\bar\rho_cR_c$.
\begin{equation}
 \frac{F}{F_{\rm ref}}=r^2,
 \qquad
 \frac{B_{\rm surf}^{\rm A0}}{B_{\rm surf,ref}}
 =r^{11/3}u^{-3}q_f^{1/3},
 \label{eq:homology-A0}
\end{equation}
Fixed $d$ and $f_{\rm ohm}$ give exponent $11/3$.

F1 fixes $F$ via $F/F_{\rm ref}=1$ and holds density, dissipation, and dipole ratios constant (Equation~(\ref{eq:normalized-flux-dipole})).
\begin{equation}
 B_{\rm surf}^{\rm F1}=31.2~\mu{\rm T}\;r^3u^{-3}q_f^{1/3}.
 \label{eq:F1-surface}
\end{equation}
The cases use fixed $F$ and $F\propto R_c^2$.

Both laws use $R_{c,\rm ref}=3850$~km and $B_{\rm surf,ref}=31.2$~$\mu$T. The plotting coordinate is $30$~$\mu$T.

\begin{equation}
 \begin{aligned}
 \frac{B_{\rm surf}^{\rm F1}}{B_{\rm surf}^{\rm A0}}&=r^{-2/3},&
 \frac{\mathcal M^{\rm F1}}{\mathcal M^{\rm A0}}&=r^{-2/3},\\
 \frac{P_{\rm mag}^{\rm F1}}{P_{\rm mag}^{\rm A0}}&=r^{-4/3},&
 \frac{\Ssh^{\rm F1}}{\Ssh^{\rm A0}}&=r^{-2/9}.
 \end{aligned}
 \label{eq:field-law-ratios}
\end{equation}
At fixed atmospheric radius, critical-pressure ratio is $r^{-4/3}$. F1 fields exceed A0 for $R_c<3850$~km and fall below for $R_c>3850$~km.

\subsubsection{Amplitude Reduction and Dynamo-Off Cases}

L0 and C1 test dipole multipliers $\eta_B=0$, 0.1, 0.3, and 1 under both laws.
\begin{equation}
 \begin{aligned}
 B_{\rm surf}(\eta_B)&=\eta_B B_{\rm surf}(1),\\
 \Ssh(\eta_B)&=\eta_B^{1/3}\Ssh(1),\\
 \Pcrit(\eta_B)&=\eta_B^2\Pcrit(1).
 \end{aligned}
 \label{eq:dipole-amplitude-cases}
\end{equation}
At $\eta_B=0$, standoff and clearance vanish and cap geometry is undefined.

\subsection{Atmospheric-Boundary and Shielding Calculations}

\subsubsection{Upper-Atmospheric Interaction Radius}

Active-dynamo shielding requires dayside magnetopause clearance beyond the atmospheric boundary \citep{Kubyshkina2018HD219134,Kubyshkina2026UpperAtmosphere,Lee2021ProximaExosphere}
\begin{equation}
\Ratm=R_p+h_{\rm atm},
\qquad
\xiatm=\frac{\Ratm}{R_p}=1+\frac{h_{\rm atm}}{R_p}
\label{eq:ratm}
\end{equation}

and Proxima~b uses a modeled exobase near 200~km for a 1~bar, CO$_2$-dominated Venus-like atmosphere, excluding coronae \citep{Lee2021ProximaExosphere}.

Comparisons use prescribed radii from the literature \citep{Kubyshkina2018HD219134,Kubyshkina2019Kepler11,VanLooveren2024,Kubyshkina2026UpperAtmosphere}
\begin{equation}
\xiatm=1.01,\ 1.05,\ 1.10,\ 1.25,\ 1.50,\ 2.00.
\label{eq:xigrid}
\end{equation}

\subsubsection{Shielding Margin and Critical Pressure}

\begin{equation}
\Ssh=\frac{\Rmp}{\Ratm}
=\frac{\Rmp/R_p}{\Ratm/R_p}
=\frac{E^{-1/6}}{\xiatm}.
\label{eq:ssh}
\end{equation}
The magnetopause is outside ($\Ssh>1$), at ($\Ssh=1$), or inside ($\Ssh<1$) the boundary.
\begin{equation}
\Pcrit=\Pmag\left(\frac{R_p}{\Ratm}\right)^6
=\Pmag\xiatm^{-6},
\label{eq:pcrit}
\end{equation}
Clearance criterion $\Ssh>1\Longleftrightarrow\Pext<\Pcrit$.

Clearance fraction
\begin{equation}
\fsh(\xiatm)=\frac{N(\Rmp>\Ratm)}{N_{\rm draw}}
=\frac{N(\Ssh>1)}{N_{\rm draw}}.
\label{eq:fsh}
\end{equation}

\subsubsection{Idealized Open-Field Geometry}

For $\Rmp>\Ratm$, an axisymmetric dipole gives cap colatitude \citep{Vidotto2013,Vidotto2019}
\begin{equation}
\theta_{\rm pc}=\arcsin\!\left[\left(\frac{\Ratm}{\Rmp}\right)^{1/2}\right]
=\arcsin(\Ssh^{-1/2}),
\label{eq:theta}
\end{equation}
and open (both caps) and closed fractions \citep{Vidotto2019}
\begin{equation}
\begin{aligned}
\fopen&=1-\cos\theta_{\rm pc}=1-\sqrt{1-\frac{\Ratm}{\Rmp}},\\
\fclosed&=\cos\theta_{\rm pc}.
\end{aligned}
\label{eq:fopen}
\end{equation}
For $\Rmp\le\Ratm$, $\theta_{\rm pc}$, $\fopen$, and $\fclosed$ are undefined (\texttt{boundary\_not\_cleared}). Excluded effects include reconnection, orientation, tilt, multipoles, the Alfv\'enic regime, orbital variability, and magnetopause currents \citep{Vidotto2013,NicholsMilan2016,Saur2013}.

\subsection{Statistical Analysis and Uncertainty Propagation}
\label{sec:repair-sampling}

L0 sampling \citep{Helton2006} uses $20{,}000$ draws per exoplanet/control case (NumPy PCG64, seed 20260811).

L0 clips split-normal mass at $0.01M_\oplus$ and radius at $0.1R_\oplus$. Clip ${\rm CMF}\sim\mathcal{N}({\rm CMF}_0,(0.25{\rm CMF}_0)^2)$ to $[0.03,0.80]$. Draw $q_f$ log-uniformly on $[0.1,10]$ and pressure log-uniformly.

Core rescaling fixes density \citep{Unterborn2016,Baumeister2025}.
\begin{equation}
R_c=R_{c,0}
\left[
\left(\frac{M}{M_0}\right)
\left(\frac{{\rm CMF}}{{\rm CMF}_0}\right)
\right]^{1/3}.
\label{eq:rcmc}
\end{equation}
A0 uses the power proxy (Section~\ref{sec:scaling-resolution-methods})
\begin{equation}
P_{\rm conv}=P_{{\rm conv},\oplus}
\left(\frac{R_c}{R_{c,\oplus}}\right)^2q_f,
\label{eq:pconvmc}
\end{equation}
and Equations~(\ref{eq:bdip}), (\ref{eq:mdip}), (\ref{eq:bsurf}), (\ref{eq:pmag}), (\ref{eq:exposure}), and (\ref{eq:rmp}), then (\ref{eq:ssh})--(\ref{eq:fopen}) at each $\xiatm$. Report 16th/50th/84th percentiles of $B_{\rm surf}$, $\log E$, $\Rmp/R_p$, $\Ssh$, and $\log_{10}\Ssh$, surface clearance
\begin{equation}
f(\Rmp>R_p)=\frac{N(\Rmp/R_p>1)}{20{,}000}
\label{eq:frmp}
\end{equation}
and boundary clearance $\fsh$. Open-field percentiles use valid $\Ssh>1$ draws.

Sensitivity is measured using Spearman correlations with $\log_{10}\Ssh$ \citep{Spearman1904} and one-at-a-time 16th--84th percentile widths \citep{Helton2006} for $\log_{10}\Ssh$. A common $\xiatm$ shifts all $\log_{10}\Ssh$ values by the same amount. L0 and P1 clip draws at the bounds. P2 samples mass and radius above their lower bounds and truncates CMF to $[0.03,0.80]$. P3 uses revised mass and radius draws with a fixed source-paired CMF. C1--C3 fix the chemically derived CMF because independent 25\% changes would break mass balance. C2 and C3 use $q_{\rm Fe}^{\rm cat}=0.2$ and 0.8, respectively, compared with the baseline of 0.494, at fixed Ni, density, and forcing.

Revised branches require finite positive geometry, $0\le{\rm CMF}<1$, $R_c<R_p$, and
\begin{equation}
 \rho_{\rm BSP}=\frac{(1-{\rm CMF})M_p}
 {(4\pi/3)(R_p^3-R_c^3)}<\rho_c.
 \label{eq:repair-densitymask}
\end{equation}
For validity mask $V$,
\begin{equation}
 \begin{aligned}
 \fsh^{(V)}&=\frac{N(V\,\cap\,\{\Ssh>1\})}{N(V)},\\
 f_{\rm clear,all}&=\frac{N(V\,\cap\,\{\Ssh>1\})}{N_{\rm draw}}.
 \end{aligned}
 \label{eq:repair-fractions}
\end{equation}
Proxima~b uses $\xiatm=1+200~{\rm km}/R_p$, so ranks may differ from fixed $\xiatm$.

\subsubsection{Paired comparisons and sampling error}
\label{sec:scaling-resolution-sampling}
Within each structural branch, A0 and F1 use the same draws and validity mask. Clopper--Pearson intervals measure finite Monte Carlo error for each clearance fraction.
Paired differences $D_j=I_j^{\rm F1}-I_j^{\rm A0}$ have Monte Carlo standard error $s_D/\sqrt{N_V}$. At $\eta_B=0$, clearance vanishes. Analytic pressure integration provides a cross-check.

At fixed normalized boundary and core density, log derivatives of $\Ssh$ are $11/27$ (A0) or $1/3$ (F1) for mass or CMF, and $-1$, $1/9$, and $-1/6$ for radius, heat flux, and pressure.

\subsection{Numerical Verification and Reproducibility Scope}

Verification checks magnetic pressure and dipole balance \citep{NicholsMilan2016,Vidotto2019,Brain2024}
\begin{equation}
\begin{aligned}
\Pmag&=\frac{B_{\rm surf}^2}{2\mu_0}, &
E&=\frac{\Pext}{\Pmag},\\
\log E&=\log_{10}E, &
\frac{\Rmp}{R_p}&=E^{-1/6},
\end{aligned}
\label{eq:validation-base}
\end{equation}
and Equations~(\ref{eq:ratm}), (\ref{eq:ssh}), and (\ref{eq:pcrit}), including pressure--clearance equivalence. Valid dipole caps \citep{Vidotto2019} satisfy $\sin^2\theta_{\rm pc}=\Ratm/\Rmp$, $\fopen=1-\cos\theta_{\rm pc}$, $\fclosed=\cos\theta_{\rm pc}$, and $\fopen+\fclosed=1$.

\subsection{Assumptions and Limitations}

The first-order, two-layer interior rescales core radius at fixed density (Equations~\ref{eq:rcdet} and \ref{eq:rcmc}), a simplification of rocky-planet interior modeling \citep{SotinJacksonSeager2010,Unterborn2016,Baumeister2025}.
L0 preserves source geometry and scenario CMF and screens geometry alone.
Revised branches require positive finite geometry, admissible CMF and core radius, and a denser core (Equation~\ref{eq:repair-densitymask}).
P1--P3 treat the source core Fe column as total core mass and weight paired endpoints equally (Equation~\ref{eq:repair-sourcepair}).
The model omits a self-consistent equation of state, volatile layers, ferric Fe, core light elements, and thermal evolution.
Chemical branches use Si-normalized stellar abundances as proxies for bulk composition \citep{Hinkel2014,Hinkel2016Comparison,Dorn2017AbundanceProxies,HinkelUnterborn2018}, partition only Fe and Ni into the core, and assign silicate oxygen stoichiometrically, independent of stellar oxygen (Equations~\ref{eq:repair-partition} and \ref{eq:repair-oxygen}).
They reject infeasible inventories, conserve Fe, and couple chemistry to the field through core mass and radius alone (Equations~\ref{eq:repair-tcat}, \ref{eq:repair-feclosure}, and \ref{eq:repair-exponents}).
Common abundance offsets cancel (Equation~\ref{eq:repair-cations}), so scaled-solar compositions are assigned scenarios.
Lithology classes describe composition without assuming equilibrium \citep{PutirkaRarick2019}.
Olivine--orthopyroxene--clinopyroxene normalization requires complete nonnegative coordinates and retains signed diagnostics, residual FeO, and validity flags.
Free silica and magnesiowuestite/periclase require separate allocation.
A0 uses core--mantle boundary area as a power proxy (Equation~\ref{eq:pconv}).
Interpreting its exponent as energy-flux scaling assumes constant-density homologous shells with fixed fractional inner-core radius, profiles, thermal expansivity-to-specific-heat ratio, dipole transfer, and ohmic fraction (Equation~\ref{eq:homology-A0}) \citep{ChristensenAubert2006,Christensen2009Flux}.
F1 fixes the shell factor and density, ohmic, and dipole-transfer ratios (Equation~\ref{eq:F1-surface}).
Both are unweighted, nonexhaustive cases with shared reference scales and without independent Earth or PREM calibration (Section~\ref{sec:scaling-resolution-methods}).
Field amplitudes describe dipole capacity conditional on dynamo operation \citep{OlsonChristensen2006,Christensen2010}.
Dynamo-off cases give zero intrinsic clearance and undefined cap areas (Equation~\ref{eq:dipole-amplitude-cases}).
Effective flux ratios and amplitude multipliers leave absolute flux, efficiency, cooling history, lifetime, and rotation-dependent field geometry unconstrained (Section~\ref{sec:scaling-resolution-methods}).
The static stellar pressure proxy represents ram, thermal, and magnetic stresses \citep{Vidotto2013,NicholsMilan2016,Brain2024} using inverse-square dilution and adopted host-class weights (Equation~\ref{eq:pext}).
System-specific wind studies inform the pressure ranges adopted for Proxima~b and TRAPPIST-1 \citep{Garraffo2016,Garraffo2017,Garraffo2022}.
The ideal dipole balance used here omits wind and orbital variability, field orientation, reconnection, current enhancement, and geometric coefficients (Equation~\ref{eq:rmp}) \citep{NicholsMilan2016,Vidotto2019,Brain2024}.
Shielding denotes dayside clearance of a prescribed atmospheric radius (Equation~\ref{eq:ssh}) \citep{Zuluaga2013}.
Proxima~b's modeled exobase near 200~km assumes a 1~bar CO$_2$-dominated Venus-like atmosphere \citep{Lee2021ProximaExosphere}.
The adopted boundary excludes extended coronae, and its normalized radius is recomputed for each planetary radius draw (Section~\ref{sec:repair-sampling}).
Generic radii are discrete scenarios (Equation~\ref{eq:xigrid}) because published atmosphere models do not provide a uniform present-day boundary across the sample \citep{Kubyshkina2018HD219134,Kubyshkina2019Kepler11,VanLooveren2024,Kubyshkina2026UpperAtmosphere}.
Exobase, ionopause, and thermospheric boundaries retain distinct meanings.
Axisymmetric cap areas require clearance \citep{Vidotto2013,Vidotto2019} and omit tilt, multipoles, and Alfv\'enic effects \citep{Vidotto2013,NicholsMilan2016,Saur2013}.
Actual open flux and induced or ionospheric obstacles lie outside the calculation \citep{NicholsMilan2016,Saur2013,Brain2024}.
L0/P1 clip draws, P2 conditions mass and radius and truncates CMF, P3 fixes source-paired CMF, and C1--C3 fix chemical CMF for closure (Section~\ref{sec:repair-sampling}).
C2/C3 vary the Fe cation-concentration ratio at fixed Ni cation-concentration ratio, density, and forcing.
Flux and pressure draws are log-uniform.
Unknown observational and same-host covariances motivate independent sampling.
Host chemistry, mineralogy, rotation, dynamo state, and Solar System controls are unsampled (Sections~\ref{sec:repair-sampling} and \ref{sec:scaling-resolution-sampling}).
Structural rejections are distinct from valid non-clearances (Equation~\ref{eq:repair-fractions}).
Scenario percentiles and local sensitivities characterize prescribed inputs \citep{Helton2006}, and binomial intervals quantify Monte Carlo sampling error (Section~\ref{sec:scaling-resolution-sampling}).
Observational confidence, dynamo likelihood, and habitability require separate evidence \citep{Christensen2010,Brain2024,Gunell2018,Gillmann2024}.
Verification establishes computational consistency with archived outputs.
Incomplete uncertainty inputs and unavailable original code and draw arrays limit reproducibility, and physical validation and present planetary states remain outside its scope.

\subsection{Computational and AI-Assisted Workflow}

Following the AAS guidelines on AI and large language models \citep{AAS2026}, I used ChatGPT (GPT-6) for Python computation, data processing, uncertainty analysis, figure code, and manuscript drafting, chiefly of the methods. All results derive from the reported data, equations, and assumptions; no data were generated by AI. I take full responsibility for the originality, scientific process, and content of this work. More broadly, I expect AI-assisted computation and coding to be of considerable interest to the geophysical and planetary science communities.

\clearpage
\input{sections/integrated_results.tex}

\section{Discussion}

\subsection{What the iron budget constrains}
\label{sec:repair-discussion}

The peridotite classification persisted across a wide range of core masses (Section~\ref{sec:integrated-results}). Mass and radius alone admit mixtures of metal, silicate, and water \citep{Seager2007,SotinJacksonSeager2010,ZengSasselov2013}. Core light elements, mantle structure, and the equation of state further affect the inferred core radius \citep{Unterborn2016,Suissa2018}, as do water layers in the interior models of \citet{RodriguezMozosMoya2022}.

Stellar Fe, Mg, and Si narrow these possibilities \citep{Dorn2017AbundanceProxies,HinkelUnterborn2018}, although Hypatia coverage and abundance scales vary among surveys \citep{Hinkel2014,Hinkel2016Comparison}. As in mass--radius inversions \citep{Seager2007,ZengSasselov2013}, a physical bound can expose incompatible inputs. Violating $0\leq f_{\rm Fe}^{\rm core}\leq1$ rules out the L0 iron allocation on the assumed mass basis. It does not identify which input failed. C1 balances Fe for all three dry abundance recipes. The resulting core radii still depend on the assumed densities (Tables~\ref{tab:composition-integrated} and~\ref{tab:capacity-integrated}).

The oxide ratio of \citet{PutirkaRarick2019} responds to mantle FeO. The normalized Ol/Opx/Cpx coordinates depend only on Mg, Si, and Ca in the adopted transformation. The six C2 class changes therefore reflect a single shared composition crossing an oxide threshold. The negative FeO residual in this case precludes a nonnegative four-phase mixture in this basis. Differentiation and volatile content remain uncertain \citep{Baumeister2025}.

Low densities \citep{Lissauer2013} and atmospheric evolution models \citep{Kubyshkina2019Kepler11} put the Kepler-11 planets outside the dry model's domain. LHS~1140~b enters the primary sample only as a maximum-rocky case because its mass and radius also admit volatile-rich interiors \citep{Cadieux2024,Damiano2024}.

\subsection{Separating core size from the magnetic scaling law}
\label{sec:scaling-resolution-discussion}

For 55 Cancri e, using the matched core mass and radius for the A component raised the nominal A0 surface field from 56.74 to 71.65~$\mu$T. Deriving CMF from the Fe--Ni budget then lowered it to 21.17~$\mu$T. At $2R_p$, P3 and C1 both hold CMF fixed within each model and give clearance fractions of 0.7745 and 0.2639. P2 also varies CMF, so its comparison with C1 mixes the effects of core size and sampling (Table~\ref{tab:clearance-integrated}).

The increase in dipole moment $\mathcal{M}$ with $R_c$ follows directly from the assumed laws (Figure~\ref{fig:integrated-capacity}). At fixed $q_f$, A0 gives $\mathcal{M}\propto R_c^{11/3}$ for homologous, constant-density cores. F1 fixes the shell factor and gives $\mathcal{M}\propto R_c^3$. The laws cross at the adopted reference radius $R_c=3850$~km. F1 predicts the stronger field below that radius and A0 above it. Kepler-442b's nominal C1 core (3925~km) lies just above the crossover, while lower-mass draws can fall below it and gain clearance under F1.

As in the convecting-core estimates of \citet{LopezMorales2012}, these amplitudes presuppose a working dynamo. Core cooling and crystallization affect how long it can operate \citep{Gaidos2010}. \citet{DriscollOlson2011} relate core energetics to field generation, and \citet{Zuluaga2013} track how thermal evolution changes magnetic protection. Even an active dynamo can yield a weak dipole \citep{RodriguezMozosMoya2022}. Venus and Mars illustrate why core size alone cannot establish present activity \citep{Laneuville2020,Brain2024}. A basal magma ocean could also generate a field comparable to the core field \citep{Lherm2026}.

\subsection{Why nominal and sampled clearance differ}

Following the exobase comparison in Section~6.1 of \citet{Zuluaga2013}, the relevant test is $\Rmp>\Ratm$. At $\xiatm=1.10$, Kepler-442b and HD~219134 c both round to $\fsh=1.000$ under L0/A0. Kepler-442b cleared all 20,000 draws, whereas HD~219134 c missed five. Their nominal margins differ ($\Ssh=4.84$ and $\Ssh=2.90$), and at $\xiatm=2.00$ the fractions fall to 0.99930 and 0.93965, respectively. Kepler-442b's mass is inferred. For HD~219134 b/c, irradiation and upper-atmospheric heating also affect escape \citep{Kubyshkina2018HD219134}.

At fixed field strength, doubling the boundary radius reduces $\Pcrit$ by a factor of 64. For 55 Cancri e, L0/A0 gives $\fsh=0.996$ at $1.10R_p$ and 0.921 at $\xiatm=1.50$. This calculation omits magma--atmosphere exchange.

The standoff distance varies with the inverse sixth root of external pressure. The adopted pressures span two decades for most planets and three for Proxima~b. The resulting sensitivity is consistent with variable M-dwarf winds \citep{Vidotto2013,Garraffo2016,Garraffo2017,Garraffo2022}. For Proxima~b, the 200~km exobase belongs to one Venus-like atmosphere \citep{Lee2021ProximaExosphere}. Proxima~b's irradiation and volatile history permit other states \citep{Ribas2016Proxima}. Wind pressure varies with orbital phase and stellar magnetic structure \citep{Garraffo2016,Garraffo2022}, and ion outflow depends on the atmospheric response \citep{GarciaSage2017}.

For TRAPPIST-1e, f, and g, nominal L0/A0 margins of 0.93, 1.05, and 1.15 at $1.10R_p$ correspond to $\fsh=0.852$, 0.882, and 0.893. The sampled pressures ($10^3$--$10^5$ times Earth's reference pressure) often lie well below the nominal values. Wind variability \citep{Garraffo2017}, ion escape \citep{Dong2018TRAPPIST}, and differences in secondary atmospheres \citep{VanLooveren2024} complicate the choice of a representative boundary (Table~\ref{tab:clearance-integrated}).

\subsection{What clearance can tell us about an atmosphere}

The exobase comparison of \citet{Zuluaga2013} asks whether the magnetopause extends beyond the upper atmosphere. For an ideal dipole, the margin also sets the cap area. The caps expand as $\Ssh$ approaches unity from above. For Proxima~b at $1.10R_p$, the L0/A0 median $\fopen=0.470$ describes only the 11,415 cleared draws. In the remaining 42.9\%, $\Rmp\leq\Ratm$ leaves the cap area undefined. Assigning $\fopen=1$ would confuse a failed geometric test with a fully open field.

Reconnection and field orientation alter magnetic connectivity \citep{Saur2013,NicholsMilan2016}. A planet can sustain an induced obstacle even without an intrinsic dipole. An intrinsic field can intercept more wind power and channel ions out along polar field lines \citep{Gunell2018}. Outflow also depends on composition and forcing \citep{GarciaSage2017,Dong2018TRAPPIST}, ion supply, energy transfer, and transport \citep{RamstadBarabash2021}. Atmospheric evolution further depends on stellar XUV and interior volatile supply \citep{Gillmann2024,Segura2026}.

In sub-Alfv\'enic flow, Alfv\'en wings can carry energy between star and planet \citep{Saur2013}. Escape can increase that power \citep{Presa2026}, and Solar System scalings can overestimate radio emission \citep{ElekesVidotto2026}. Indirect field estimates therefore require a model of the plasma and field geometry \citep{Brain2024,Strugarek2025Detecting}. The recurring signal in GJ~436 \citep{Revilla2026} and magnetic variability of GJ~729 \citep{Brown2026} illustrate the value of observations over multiple stellar cycles.

\subsection{Mantle composition and habitability}

The mantle classes of \citet{PutirkaRarick2019} describe bulk chemistry. Translating them into surface conditions requires models of heat transport and volatile exchange \citep{VanHoolst2019,Spohn2026}. Mantle convection affects cooling and outgassing \citep{Gillmann2024,Baumeister2025}, and core fraction can influence the lifetime of a silicate dynamo \citep{Lherm2026}. In C1, chemistry affects clearance only through core geometry. Neither $R_{\rm lith}$ nor a serpentinization weight enters $\Ssh$, $\fsh$, or $\fopen$.

Silicate weathering can regulate climate \citep{Walker1981}. Carbon cycling can persist under a stagnant lid \citep{FoleySmye2018}, and some waterworlds can retain liquid water with little mantle exchange \citep{KiteFord2018}. SEPHI~2.0 combines magnetic and atmospheric criteria with other habitability indicators \citep{RodriguezMozos2025}. The photosynthetic habitable zone of \citet{Hall2023PHZ} requires both surface liquid water and positive net oxygenic photosynthesis. A peridotitic mantle and a large standoff distance establish neither condition.

\section{Conclusions}

The dry Fe--Ni model gave smaller cores and weaker nominal dipoles than the baseline for all nine primary planets, yet all nine mantles remained in the peridotite field. At $\xiatm=2$, the largest absolute drop in A0 clearance occurred for HD~219134 b, from 0.79615 to 0.39494. Kepler-442b retained the highest fraction, 0.99300, conditional on its inferred mass and an active dipole.

At $2R_p$, switching from A0 to F1 on the same C1 draws lowered clearance from 0.26390 to 0.16940 for 55 Cancri e and raised it from 0.00135 to 0.00505 for Proxima~b. Even for Kepler-442b, reducing the F1 dipole to a tenth of its nominal strength lowered clearance from 0.99495 to 0.34085.

I extended the exobase test of \citet{Zuluaga2013} to prescribed boundaries spanning $\xiatm=1.01$--2.00. The nominal margin $\Ssh=\Rmp/\Ratm$ and critical pressure $\Pcrit=\Pmag\xiatm^{-6}$ describe a single case. The clearance fraction counts draws with $\Ssh>1$. Under the L0/A0 sampling assumptions, external pressure contributed most to the uncertainty in the margin. For Proxima~b and TRAPPIST-1, the most useful next step is to pair stellar wind models with atmospheric radii calculated for each planet. Geometric clearance alone cannot establish atmospheric survival, surface radiation dose, or habitability.

\section*{Author Contributions \& Acknowledgments}

Conceptualization, methodology, investigation, resources, data curation, formal analysis, visualization, writing---original draft preparation, writing---review and editing, project administration, and funding acquisition, R.M.H. I acknowledge the NASA Exoplanet Archive and Hypatia Catalog frameworks represented in the source database. OpenAI ChatGPT (GPT-6 Pro; accessed 2026 November) assisted with language editing, python code drafting, numerical consistency checks, and preliminary figure and table preparation via python coding. I accept full responsibility for the submitted work. This research was supported in part by the NASA Rhode Island Space Grant under award 80NSSC20M0053, subaward 00002512. Any opinions, findings, conclusions, or recommendations expressed in this material are those of the authors and do
not necessarily reflect the views of NASA or NASA RI Space Grant.

\section*{Conflicts of Interest}

I declare no conflicts of interest. The funders had no role in the design of the study; the collection, analysis, or interpretation of data; the writing of the manuscript; or the decision to publish the results.

\section*{Abbreviations}

The following abbreviations are used in this manuscript:\\
\noindent
\begin{tabular}{@{}ll}
BSP & bulk silicate planet\\
CMB & core--mantle boundary\\
CMF & core mass fraction\\
MHD & magnetohydrodynamic\\
Opx & orthopyroxene\\
Cpx & clinopyroxene\\
RV & radial velocity\\
TTV & transit-timing variation\\
\end{tabular}

\clearpage
\bibliographystyle{aasjournalv7}
\bibliography{references}

\clearpage
\input{sections/integrated_figures.tex}
\input{tables/all_integrated.tex}

\end{document}

%% file: sections/integrated_results.tex
\section{Results}
\label{sec:integrated-results}

Under the A0 field law, replacing the baseline interior (L0) with the dry Fe--Ni model (C1) reduced clearance at $2R_p$ for all nine primary planets. The fraction of draws clearing that boundary fell from 0.66130 to 0.26390 for 55 Cancri e and from 0.99930 to 0.99300 for Kepler-442b (Table~\ref{tab:integrated-compact}).

\begin{table*}[t]
\centering
\caption{Core composition, equatorial field, and atmospheric clearance at $\eta_B=1$. Each of the three C1 compositions applies to the planets listed in panel (a). P denotes the common nominal structure of P1--P3. In panel (c), $\Ssh$ is nominal and $\widetilde{f}_{\rm open}$ is the median over cleared draws only. Clearance fractions use each branch's valid draws. Values rounded to 1.000 can include failures.}\label{tab:integrated-compact}
\small
\setlength{\tabcolsep}{2pt}
\begin{tabular*}{\textwidth}{@{\extracolsep{\fill}}llrrr@{}}
\toprule
\multicolumn{5}{@{}l}{\textbf{(a) C1 composition}}\\
Abundance source & Planets & CMF & $X_{\rm Fe,core}$ & $R_{\rm lith}$\\
\midrule
55 Cancri A & 55 Cancri e & 0.1919 & 0.9194 & 1.118\\
HD~219134 & HD~219134 b, c & 0.1659 & 0.9176 & 1.117\\
Scaled solar & Kepler-442b, LHS~1140~b, Proxima~b, TRAPPIST-1e, f, g & 0.2021 & 0.9200 & 1.035\\
\bottomrule
\end{tabular*}
\par\medskip
\begin{tabular*}{\textwidth}{@{\extracolsep{\fill}}lrrrrr@{}}
\toprule
\multicolumn{6}{@{}l}{\textbf{(b) Nominal equatorial surface field} ($\mu$T)}\\
Planet & L0/A0 & L0/F1 & P/A0 & C1/A0 & C1/F1\\
\midrule
Kepler-442b     & 37.04 & 30.61 & 38.33 & 13.92 & 13.74\\
HD~219134 c     & 49.97 & 37.38 & 67.25 & 17.42 & 15.78\\
HD~219134 b     & 46.39 & 34.08 & 57.91 & 16.17 & 14.39\\
55 Cancri e     & 56.74 & 36.12 & 71.65 & 21.17 & 16.12\\
LHS~1140~b      & 49.49 & 33.75 & 55.51 & 18.60 & 15.15\\
Proxima~b       & 31.41 & 31.03 & 32.85 & 11.80 & 13.93\\
TRAPPIST-1g     & 30.46 & 28.63 & 26.38 & 11.45 & 12.86\\
TRAPPIST-1f     & 28.67 & 28.42 & 25.37 & 10.77 & 12.76\\
TRAPPIST-1e     & 25.57 & 27.74 & 24.31 &  9.60 & 12.45\\
\bottomrule
\end{tabular*}
\par\medskip
\begin{tabular*}{\textwidth}{@{\extracolsep{\fill}}lrrrrrrrr@{}}
\toprule
\multicolumn{9}{@{}l}{\textbf{(c) Margins, open areas, and clearance fractions}}\\
 & \multicolumn{5}{c}{L0/A0} & \multicolumn{2}{c}{C1/A0} & \multicolumn{1}{c}{C1/F1}\\
\cmidrule(lr){2-6}\cmidrule(lr){7-8}\cmidrule(l){9-9}
Planet & $\Ssh$ & $\widetilde{f}_{\rm open}$ & $\fsh$ & $\fsh$ & $\fsh$ & $\fsh^{(V)}$ & $\fsh^{(V)}$ & $\fsh^{(V)}$\\
$\xiatm$ & 1.10 & 1.10 & 1.10 & 1.50 & 2.00 & 1.10 & 2.00 & 2.00\\
\midrule
Kepler-442b     & 4.84 & 0.112 & 1.000 & 1.000 & 0.99930 & 1.000 & 0.99300 & 0.99495\\
HD~219134 c     & 2.90 & 0.193 & 1.000 & 0.996 & 0.93965 & 1.000 & 0.65218 & 0.60847\\
HD~219134 b     & 2.38 & 0.241 & 0.999 & 0.971 & 0.79615 & 0.977 & 0.39494 & 0.34538\\
55 Cancri e     & 2.10 & 0.280 & 0.996 & 0.921 & 0.66130 & 0.937 & 0.26390 & 0.16940\\
LHS~1140~b      & 1.91 & 0.312 & 0.990 & 0.862 & 0.55115 & 0.877 & 0.17260 & 0.11330\\
Proxima~b       & 1.32 & 0.470 & 0.571 & 0.301 & 0.09670 & 0.298 & 0.00135 & 0.00505\\
TRAPPIST-1g     & 1.15 & 0.416 & 0.893 & 0.578 & 0.23425 & 0.578 & 0.01385 & 0.02585\\
TRAPPIST-1f     & 1.05 & 0.422 & 0.882 & 0.565 & 0.21905 & 0.563 & 0.00925 & 0.02535\\
TRAPPIST-1e     & 0.93 & 0.437 & 0.852 & 0.509 & 0.18280 & 0.506 & 0.00355 & 0.02340\\
\bottomrule
\end{tabular*}
\end{table*}

\subsection{Iron partitioning and magnetic capacity}
\label{sec:integrated-result-1}
\label{sec:integrated-result-2}

Only TRAPPIST-1f and g satisfied the L0 iron budget ($f_{\rm Fe}^{\rm core}=0.949/0.932$, respectively). The other seven ratios exceeded unity and were excluded from Fe partitioning estimates. C1 conserved Fe and reduced nominal core mass fractions (CMFs) from 0.400--0.517 to 0.1659--0.2021 (Figure~\ref{fig:integrated-domain}, Tables~\ref{tab:master-sample} and~\ref{tab:composition-integrated}).

All nine C1 mantles fell in the peridotite field. Only 55 Cancri e and HD~219134 b/c used host-specific refractory ratios. For 55 Cancri e, replacing the L0 A/B average with the C1 recipe for A alone shifted $R_{\rm lith}$ from 1.196 to 1.118 and Ol/Opx/Cpx from 0.549/0.352/0.099 to 0.432/0.485/0.082.

Varying Fe partitioning in C2 and C3 changed CMF and $R_{\rm lith}$ but left the normalized mineral coordinates fixed. At $q_{\rm Fe}^{\rm cat}=0.2$ (C2), the scaled-solar composition shared by six planets crossed into the pyroxenite field ($R_{\rm lith}=0.808$) and gave a negative FeO residual.

The smaller C1 cores yielded weaker nominal fields under both laws (Figure~\ref{fig:integrated-capacity}). Under A0, $B_{\rm surf}\propto(\mathrm{CMF}/\rho_c)^{11/9}$ and $\Rmp\propto(\mathrm{CMF}/\rho_c)^{11/27}$ with other inputs fixed (Equation~\ref{eq:repair-exponents}).

\subsection{Pressure and atmospheric extent}
\label{sec:integrated-result-3}
\label{sec:integrated-result-4}

At $\xiatm=1.10$, nominal L0/A0 $\Pcrit$ ranged from $1.47\times10^{-4}$~Pa for TRAPPIST-1e to $7.23\times10^{-4}$~Pa for 55 Cancri e. Kepler-442b had the largest margin ($\Ssh=4.84$) because its assumed external pressure was lowest. Clearance requires $\Ssh>1$, equivalently $\Pext<\Pcrit$ (Figures~\ref{fig:integrated-pressure} and~\ref{fig:integrated-atmosphere}).

For TRAPPIST-1e, the nominal external pressure from Equation~(\ref{eq:pext}) ($2.34\times10^{-4}$~Pa) exceeded the upper sampling limit ($2.00\times10^{-4}$~Pa). Thus $\Ssh=0.93$ at $1.10R_p$ even though 17,033 of 20,000 draws cleared that boundary. For e, f, and g, median standoffs (1.51--1.60~$R_p$) exceeded nominal values (1.02--1.26~$R_p$). Nominal clearance first failed at $\xiatm=1.05$, 1.25, and 1.50, respectively.

For Proxima~b, the nominal $\Rmp/R_p=1.45$ exceeded the median of 1.20. With its inferred radius, 65.4\% of draws cleared the surface. At $1.10R_p$, the nominal margin was $\Ssh=1.32$, but its 16th percentile fell below unity. Only 11,415 draws cleared ($\fsh=0.571$). Nominal clearance failed at $\xiatm=1.50$. A 1~bar CO$_2$ atmosphere is one possible case, with a modeled exobase near 200~km beneath the extended hot-O corona \citep{Lee2021ProximaExosphere,Ribas2016Proxima}. This boundary gave nominal $\xiatm=1.0308$, $\Ssh=1.405$ (median 1.162), and clearance of 0.629 (non-clearance 0.371).

\subsection{Field law and dipole amplitude}
\label{sec:integrated-result-5}
\label{sec:integrated-result-6}

The C1 density test retained all 20,000 draws except for HD~219134 c and b (19,996 and 19,998 valid draws). At $2R_p$, F1 increased the C1 clearance count from 27 to 101 for Proxima~b and from 71 to 468 for TRAPPIST-1e. For TRAPPIST-1f and g, the C1/A0 cap medians rested on just 185 and 277 cleared draws. Kepler-442b gained 39 net clearances (0.00195) under F1 despite a weaker nominal field (Tables~\ref{tab:integrated-compact} and~\ref{tab:clearance-integrated}).

Scaling the C1/F1 dipole to $\eta_B=0.3$ lowered clearance at $2R_p$ to 0.78780 for Kepler-442b and 0.13928 for HD~219134 c. At $\eta_B=0.1$, only Kepler-442b had any clearances (0.34085). Zero amplitude precludes intrinsic clearance by construction (Figure~\ref{fig:integrated-contrasts}, Table~\ref{tab:clearance-integrated}b, originally Data~S17).

External pressure ranked first for $\log_{10}\Ssh$ in all nine L0/A0 cases ($\Ssh\propto\Pext^{-1/6}$, Table~\ref{tab:capacity-integrated}). For eight planets, pressure alone gave a 16th--84th percentile width of 0.226--0.228~dex. In the full ensemble, the absolute Spearman correlation was 0.738--0.776. Proxima~b gave 0.341~dex and 0.874, respectively. Heat flux ranked second, followed by CMF.

\subsection{Comparison cases and numerical checks}
\label{sec:integrated-result-7}
\label{sec:integrated-result-8}

Among eight comparison cases, $\tau$~Ceti f had the lowest nominal $E$, conditional on its disputed 636-day signal and inferred radius. The disfavored 162-day signal of $\tau$~Ceti e served as a control \citep{Feng2017,Figueira2025}. Both gave negative olivine coordinates.

Among the volatile-rich Kepler-11 controls \citep{Kubyshkina2019Kepler11}, planet f required the largest radius correction. At fixed moment, $P_{\rm mag}\propto B_{\rm surf}^2\propto R_p^{-6}$. Using $1R_\oplus$ instead of $2.49R_\oplus$ inflated magnetic pressure by a factor of 238 (2.38~dex). The corrected values were $B_{\rm surf}=2.08~\mu$T, $P_{\rm mag}=1.72\times10^{-6}$~Pa, $\log E=-1.730$, and $\Rmp/R_p=1.94$.

Earth and Ganymede sustain dynamos, Mercury has a weak field despite its large core, and Venus and Mars lack present global dynamos \citep{Stevenson2003,Kivelson2002,Brain2024}. The rankings exclude these five Solar System bodies.

Across the P2 and C1 checks, changing the seed at 20,000 draws shifted clearance by at most 0.01085. Increasing the sample to 100,000 shifted it by at most 0.00605. Both maxima occurred for TRAPPIST-1f under C1 at $\xiatm=1.10$.

%% file: sections/integrated_figures.tex
\clearpage
\onecolumngrid
\begin{figure*}[!ht]
\centering
\includegraphics[width=\textwidth]{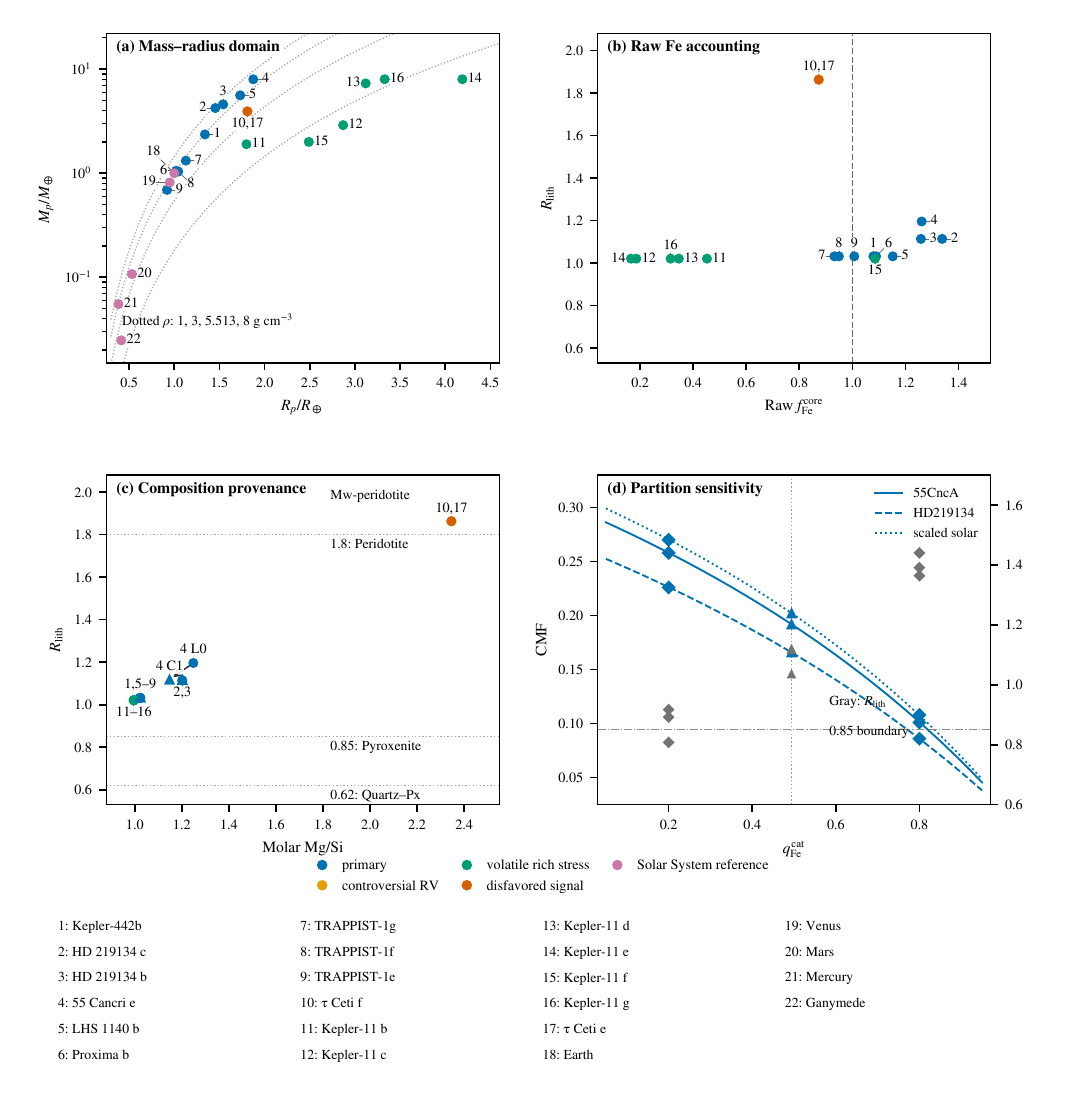}
\caption{Composition and Fe accounting. (a) L0 masses and radii with density guides and object IDs. Coincident $\tau$ Ceti controls share a label. (b) Raw L0 core Fe versus $R_{\rm lith}$, including values above the closed-reservoir bound with unverified oxygen normalization. (c) Mg/Si versus $R_{\rm lith}$, showing the 55 Cancri A/B-to-A correction and six coincident scaled-solar cases. (d) Vector-recovered CMF curves at $q_{\rm Fe}^{\rm cat}=0.494$ (C1) and 0.2/0.8 (C2/C3), with $q_{\rm Ni}^{\rm cat}=0.08$, dry oxides, and no core light elements. Gray symbols show $R_{\rm lith}$ (right axis, threshold 0.85). Throughout, circles, squares, triangles, and diamonds denote L0, P, C1, and C2/C3. Filled and open symbols denote A0 and F1. Color identifies the cohort in panels (a)--(c). In (d), blue line styles distinguish the abundance sources.\label{fig:integrated-domain}}
\end{figure*}
\clearpage
\begin{figure*}[!ht]
\centering
\includegraphics[width=\textwidth]{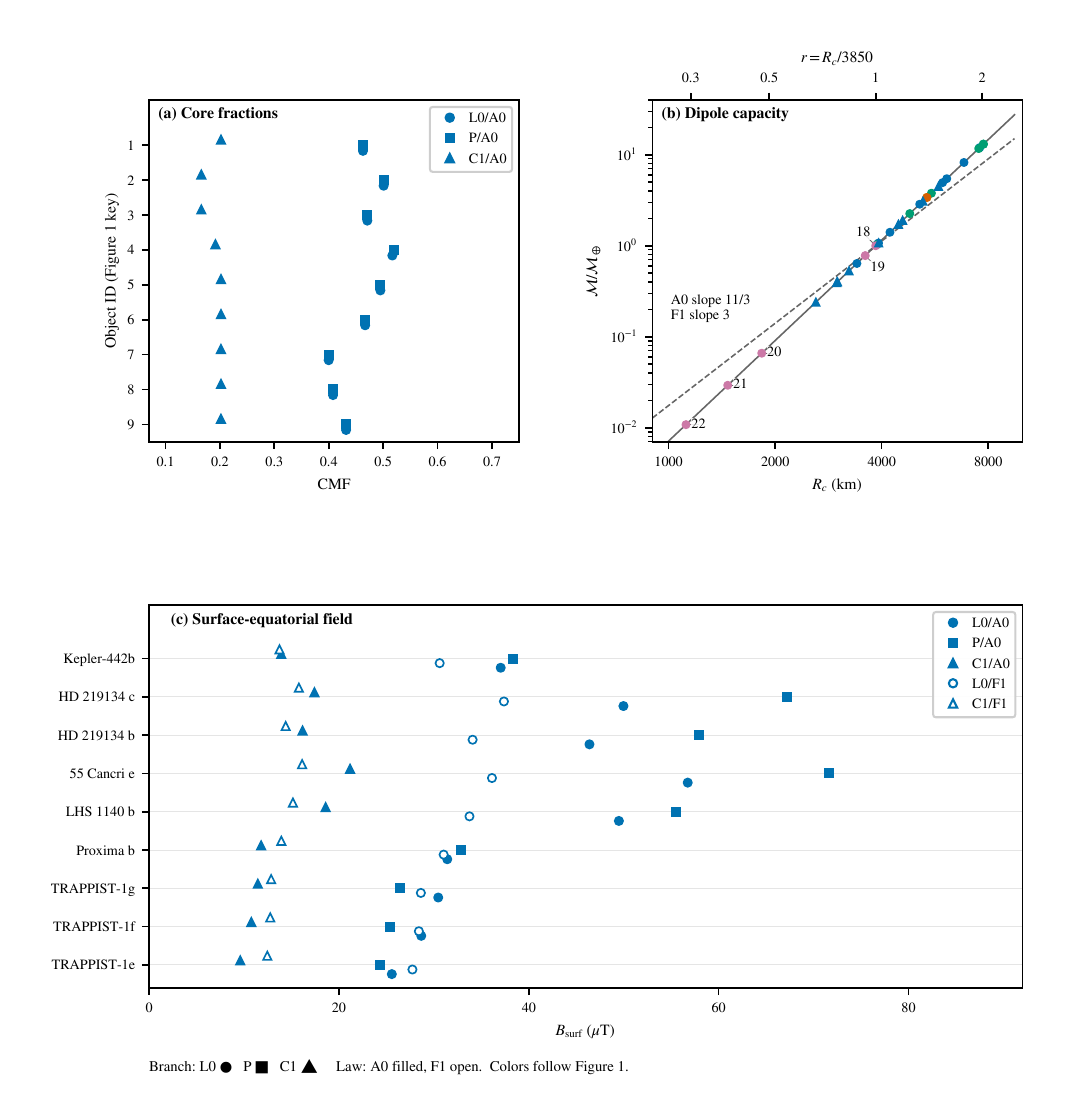}
\caption{Magnetic capacity at $\eta_B=1$. (a) L0, P, and C1 core fractions. Pairing can change $R_c$ at similar CMF. P1--P3 share nominal geometry but differ in sampling. (b) Conditional dipole moment versus $R_c$, including Solar System cases. The top axis shows $R_c/3850$ with $R_c$ in km. A0 (solid) and F1 (dashed) have slopes $11/3$ and 3 in logarithmic coordinates and intersect at 3850~km. (c) Equatorial fields for L0 and C1 under both laws and for P/A0.\label{fig:integrated-capacity}}
\end{figure*}
\clearpage
\begin{figure*}[!ht]
\centering
\includegraphics[width=\textwidth]{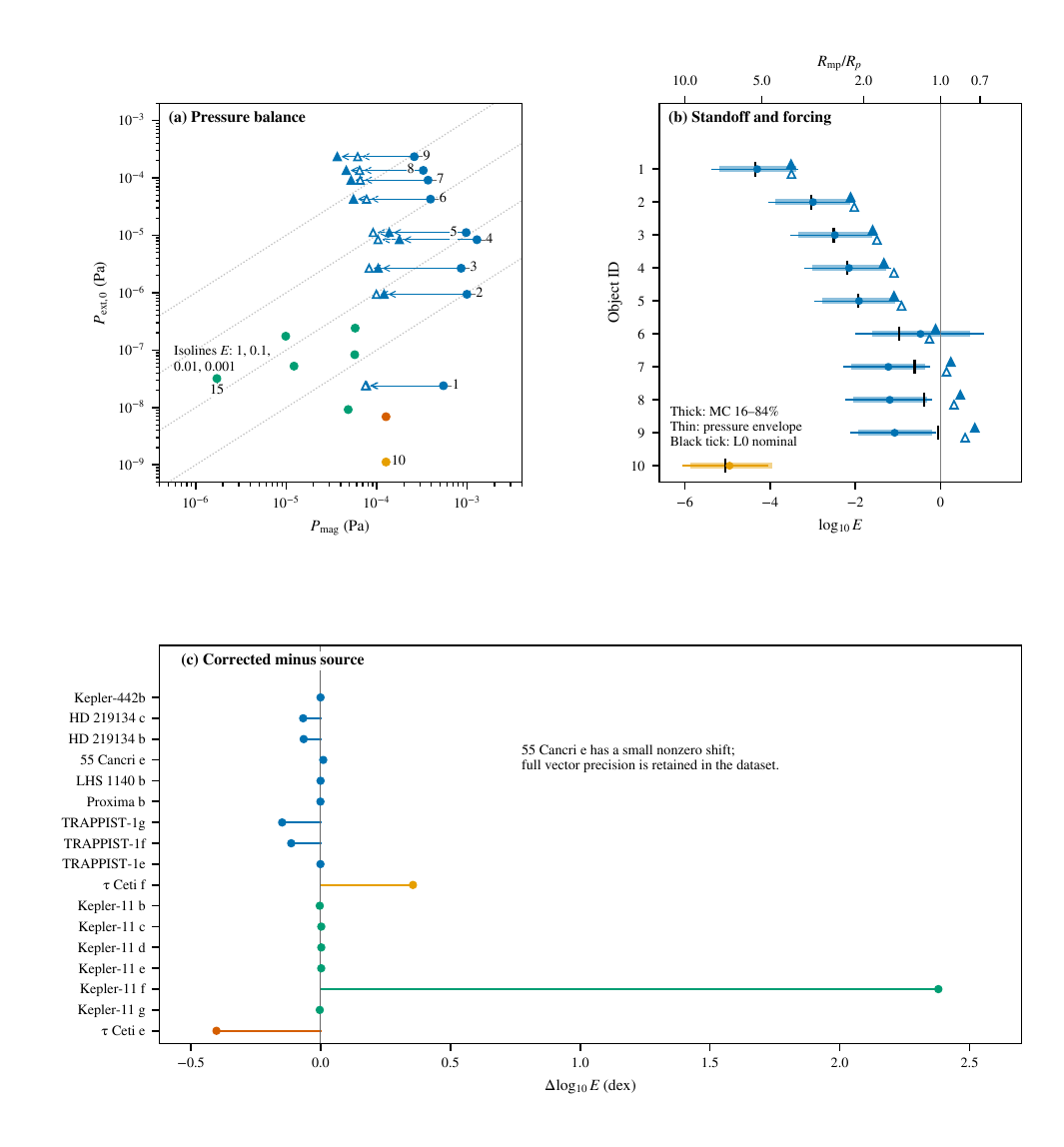}
\caption{Pressure and source audit at $\eta_B=1$. (a) L0/A0 magnetic versus external pressure with constant-$E$ guides. At fixed external pressure, arrows run from L0/A0 to C1/A0 (solid) and C1/F1 (dashed). (b) Primary cases and $\tau$ Ceti f. Thick bars span L0/A0 percentiles 16--84, thin bars isolate pressure, ticks and triangles mark nominal L0/A0 and C1, and the upper axis gives $\Rmp/R_p$. (c) Corrected minus source $\log E$ for 17 rows. The small shift for 55 Cancri e is resolved in the original vector data.\label{fig:integrated-pressure}}
\end{figure*}
\clearpage
\begin{figure*}[!ht]
\centering
\includegraphics[width=\textwidth]{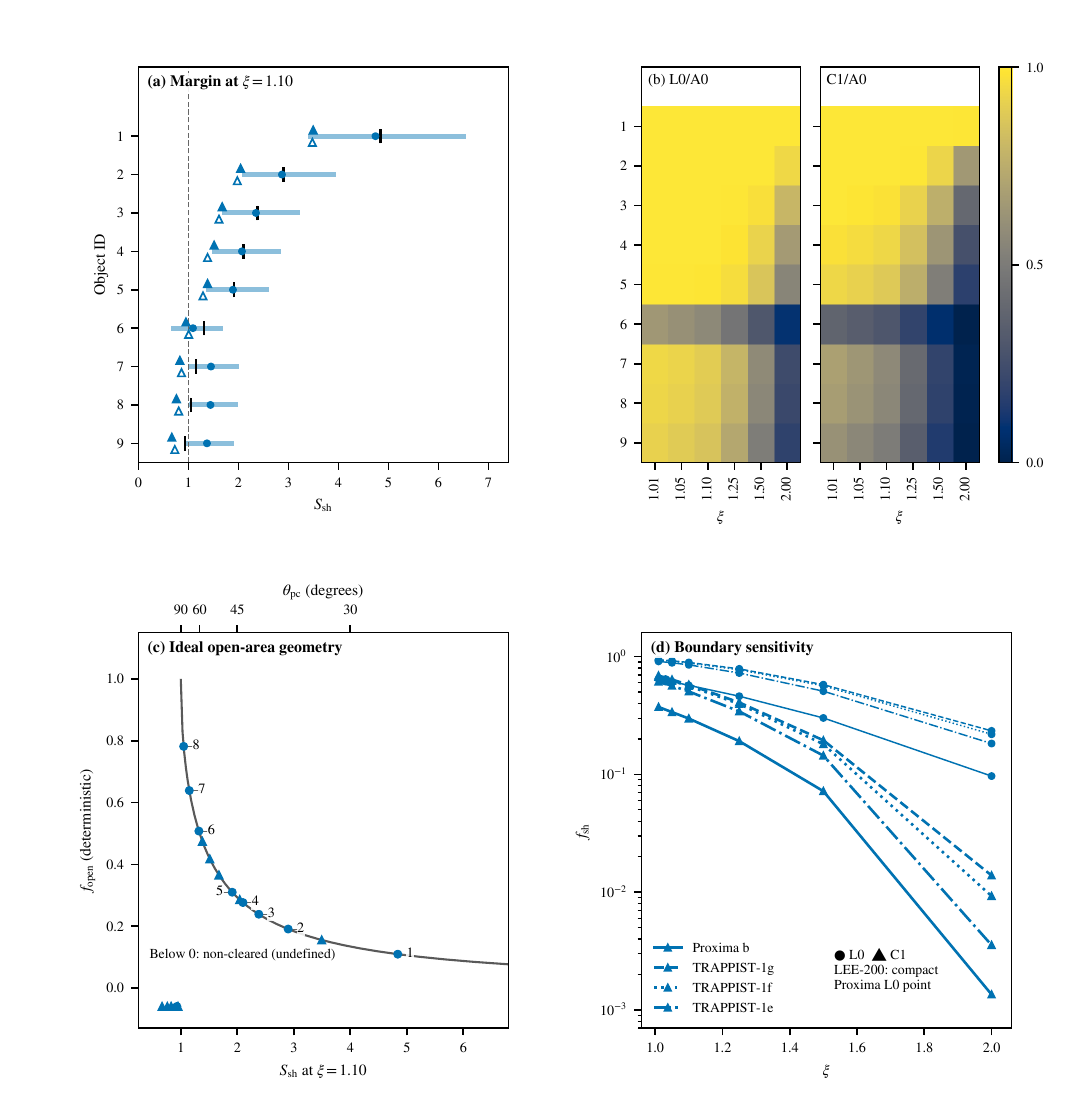}
\caption{Clearance at $\eta_B=1$. (a) L0/A0 medians, 16th--84th percentiles, and nominal L0/A0 and C1 values at $\xiatm=1.10$. (b) L0/A0 and C1/A0 fractions for six boundaries share a color scale and use separate validity masks. (c) The ideal dipole cap relation has real values for $\Ssh\ge1$. Open area and colatitude are reported only for $\Ssh>1$. Nominal points use $\xiatm=1.10$. Negative markers flag undefined caps. (d) Lines connect discrete A0 cases for Proxima~b and TRAPPIST-1g/f/e. LEE--200 marks the modeled exobase.\label{fig:integrated-atmosphere}}
\end{figure*}
\clearpage
\begin{figure*}[!ht]
\centering
\includegraphics[width=\textwidth]{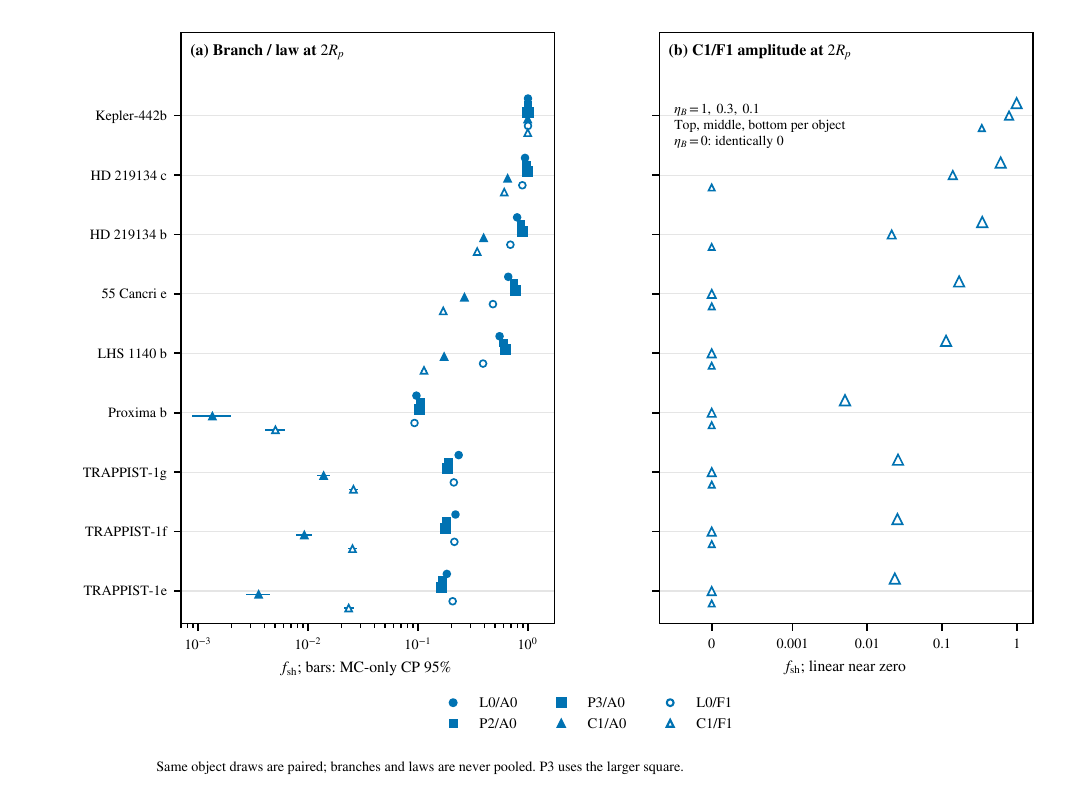}
\caption{Clearance at $\Ratm=2R_p$. (a) L0 and C1 under both laws and P2/P3 under A0 share draws within planets and use separate validity masks. Exact Clopper--Pearson 95\% intervals show sampling error where counts are available. P2/P3 show fractions only (larger squares for P3). (b) Unweighted C1/F1 cases at $\eta_B=1$, 0.3, and 0.1 from top to bottom. The symmetric-log scale includes sampled zeros. The dipole-off case is omitted.\label{fig:integrated-contrasts}}
\end{figure*}
\clearpage

\twocolumngrid

%% file: tables/all_integrated.tex
\input{tables/integrated_01.tex}
\input{tables/integrated_02.tex}
\input{tables/integrated_03.tex}
\input{tables/integrated_04.tex}
\input{tables/integrated_05.tex}

%% file: tables/integrated_01.tex
\clearpage
\begin{longrotatetable}
\pdfpageattr{/Rotate 90}
\setlength{\tabcolsep}{3pt}
\startlongtable
\begin{deluxetable*}{p{0.28989in}p{0.28989in}p{0.28989in}p{0.28989in}p{0.28989in}p{0.28989in}p{0.28989in}p{0.28989in}p{0.28989in}p{0.28989in}p{0.28989in}p{0.28989in}p{0.28989in}p{0.28989in}p{0.28989in}p{0.28989in}p{0.28989in}p{0.28989in}p{0.28989in}p{0.28989in}p{0.28989in}p{0.28989in}p{0.28989in}p{0.28989in}}
\let\endtabular\aasModernEndTabular
\tabletypesize{\footnotesize}
\tablewidth{0pt}
\tablecolumns{24}
\tablecaption{Model space and reproducibility settings. Structural branches L0, P1--P3 and C1--C3, independent field laws A0/F1, external-dipole cases $\eta_B$, and atmospheric boundaries are alternative factorial specifications, with no pooling or branch probabilities.\label{tab:model-space}}
\tablehead{\multicolumn{24}{c}{Model definitions and reproducibility}}
\startdata
\multicolumn{24}{>{\raggedright\arraybackslash}p{8.86698in}}{\textbf{(a) Structural/geochemical branches}} \\
\hline
\multicolumn{4}{>{\raggedright\arraybackslash}p{1.40864in}}{\textbf{Branch}} & \multicolumn{6}{>{\raggedright\arraybackslash}p{2.15448in}}{\textbf{Core specification}} & \multicolumn{6}{>{\raggedright\arraybackslash}p{2.15448in}}{\textbf{Sampling}} & \multicolumn{8}{>{\raggedright\arraybackslash}p{2.90031in}}{\textbf{Interpretation}} \\
\hline
\multicolumn{4}{>{\raggedright\arraybackslash}p{1.40864in}}{L0} & \multicolumn{6}{>{\raggedright\arraybackslash}p{2.15448in}}{Original draft geometry and CMF} & \multicolumn{6}{>{\raggedright\arraybackslash}p{2.15448in}}{Endpoint clipping; sampled CMF} & \multicolumn{8}{>{\raggedright\arraybackslash}p{2.90031in}}{Historical numerical baseline; chemistry not repaired} \\
\multicolumn{4}{>{\raggedright\arraybackslash}p{1.40864in}}{P1} & \multicolumn{6}{>{\raggedright\arraybackslash}p{2.15448in}}{Matched source records; A only for 55 Cnc} & \multicolumn{6}{>{\raggedright\arraybackslash}p{2.15448in}}{Endpoint clipping; sampled CMF} & \multicolumn{8}{>{\raggedright\arraybackslash}p{2.90031in}}{Source-pairing control; no chemical closure assertion} \\
\multicolumn{4}{>{\raggedright\arraybackslash}p{1.40864in}}{P2} & \multicolumn{6}{>{\raggedright\arraybackslash}p{2.15448in}}{Same source-paired structure} & \multicolumn{6}{>{\raggedright\arraybackslash}p{2.15448in}}{True conditioning; sampled CMF} & \multicolumn{8}{>{\raggedright\arraybackslash}p{2.90031in}}{Sampling control; no chemical closure assertion} \\
\multicolumn{4}{>{\raggedright\arraybackslash}p{1.40864in}}{P3} & \multicolumn{6}{>{\raggedright\arraybackslash}p{2.15448in}}{Same source-paired structure} & \multicolumn{6}{>{\raggedright\arraybackslash}p{2.15448in}}{True conditioning; fixed CMF} & \multicolumn{8}{>{\raggedright\arraybackslash}p{2.90031in}}{Fixed-CMF control for comparison with C1} \\
\enddata
\tablecomments{All quantities are conditional model outputs. A missing cell denotes information absent from this compact compilation or an undefined diagnostic; it never denotes zero. Superscript $d$ identifies closed-form derivation from printed inputs. The machine-readable master retains per-cell provenance, source precision, and original caveats.}
\end{deluxetable*}
\end{longrotatetable}
\pdfpageattr{/Rotate 0}

%% file: tables/integrated_02.tex
\clearpage
\begin{longrotatetable}
\pdfpageattr{/Rotate 90}
\setlength{\tabcolsep}{3pt}
\startlongtable
\begin{deluxetable*}{p{0.28989in}p{0.28989in}p{0.28989in}p{0.28989in}p{0.28989in}p{0.28989in}p{0.28989in}p{0.28989in}p{0.28989in}p{0.28989in}p{0.28989in}p{0.28989in}p{0.28989in}p{0.28989in}p{0.28989in}p{0.28989in}p{0.28989in}p{0.28989in}p{0.28989in}p{0.28989in}p{0.28989in}p{0.28989in}p{0.28989in}p{0.28989in}}
\let\endtabular\aasModernEndTabular
\tabletypesize{\footnotesize}
\tablewidth{0pt}
\tablecolumns{24}
\tablecaption{Master sample of 22 bodies: nine primary objects, eight non-primary exoplanet/control rows, and five unsampled Solar System references. Physical inputs and provenance are retained alongside domain role, interaction-boundary assumptions, source audit and empirical magnetic-state checks.\label{tab:master-sample}}
\tablehead{\multicolumn{24}{c}{Adopted sample, sources, and domain roles}}
\startdata
\multicolumn{24}{>{\raggedright\arraybackslash}p{8.86698in}}{\textbf{(a) All bodies, canonical order, physical inputs and cohort flags}} \\
\hline
\multicolumn{6}{>{\raggedright\arraybackslash}p{2.15448in}}{\textbf{Object}} & \multicolumn{6}{>{\raggedright\arraybackslash}p{2.15448in}}{\textbf{Cohort}} & \multicolumn{2}{>{\raggedright\arraybackslash}p{0.66281in}}{\textbf{Primary?}} & \multicolumn{4}{>{\raggedright\arraybackslash}p{1.40864in}}{\textbf{$M_p$ ($M_\oplus$)}} & \multicolumn{4}{>{\raggedright\arraybackslash}p{1.40864in}}{\textbf{$R_p$ ($R_\oplus$)}} & \multicolumn{2}{>{\raggedright\arraybackslash}p{0.66281in}}{\textbf{$\rho_p$ (g cm$^{-3}$)}} \\
\multicolumn{6}{>{\raggedright\arraybackslash}p{2.15448in}}{Kepler-442b} & \multicolumn{6}{>{\raggedright\arraybackslash}p{2.15448in}}{primary} & \multicolumn{2}{>{\raggedright\arraybackslash}p{0.66281in}}{True} & \multicolumn{4}{>{\raggedright\arraybackslash}p{1.40864in}}{2.360} & \multicolumn{4}{>{\raggedright\arraybackslash}p{1.40864in}}{1.340} & \multicolumn{2}{>{\raggedright\arraybackslash}p{0.66281in}}{5.407} \\
\multicolumn{6}{>{\raggedright\arraybackslash}p{2.15448in}}{HD 219134 c} & \multicolumn{6}{>{\raggedright\arraybackslash}p{2.15448in}}{primary} & \multicolumn{2}{>{\raggedright\arraybackslash}p{0.66281in}}{True} & \multicolumn{4}{>{\raggedright\arraybackslash}p{1.40864in}}{4.230} & \multicolumn{4}{>{\raggedright\arraybackslash}p{1.40864in}}{1.455} & \multicolumn{2}{>{\raggedright\arraybackslash}p{0.66281in}}{7.571} \\
\multicolumn{6}{>{\raggedright\arraybackslash}p{2.15448in}}{HD 219134 b} & \multicolumn{6}{>{\raggedright\arraybackslash}p{2.15448in}}{primary} & \multicolumn{2}{>{\raggedright\arraybackslash}p{0.66281in}}{True} & \multicolumn{4}{>{\raggedright\arraybackslash}p{1.40864in}}{4.590} & \multicolumn{4}{>{\raggedright\arraybackslash}p{1.40864in}}{1.542} & \multicolumn{2}{>{\raggedright\arraybackslash}p{0.66281in}}{6.902} \\
\enddata
\tablecomments{All quantities are conditional model outputs. A missing cell denotes information absent from this compact compilation or an undefined diagnostic; it never denotes zero. Superscript $d$ identifies closed-form derivation from printed inputs. The machine-readable master retains per-cell provenance, source precision, and original caveats.}
\end{deluxetable*}
\end{longrotatetable}
\pdfpageattr{/Rotate 0}

%% file: tables/integrated_03.tex
\clearpage
\begin{longrotatetable}
\pdfpageattr{/Rotate 90}
\setlength{\tabcolsep}{3pt}
\startlongtable
\begin{deluxetable*}{p{0.28989in}p{0.28989in}p{0.28989in}p{0.28989in}p{0.28989in}p{0.28989in}p{0.28989in}p{0.28989in}p{0.28989in}p{0.28989in}p{0.28989in}p{0.28989in}p{0.28989in}p{0.28989in}p{0.28989in}p{0.28989in}p{0.28989in}p{0.28989in}p{0.28989in}p{0.28989in}p{0.28989in}p{0.28989in}p{0.28989in}p{0.28989in}}
\let\endtabular\aasModernEndTabular
\tabletypesize{\footnotesize}
\tablewidth{0pt}
\tablecolumns{24}
\tablecaption{Composition, Fe accounting and lithology for L0 and the conditional dry recipes C1 ($q_{\rm Fe}^{cat}=0.494$), C2 (0.2), and C3 (0.8). These are structural/geochemical comparisons independent of A0/F1 and atmospheric boundary. Six primary rows share one imposed scaled-solar composition.\label{tab:composition-integrated}}
\tablehead{\multicolumn{24}{c}{Composition and Fe accounting}}
\startdata
\multicolumn{24}{>{\raggedright\arraybackslash}p{8.86698in}}{\textbf{(a) Primary objects and recipes; grouped comparison by quantity}} \\
\hline
\multicolumn{4}{>{\raggedright\arraybackslash}p{1.40864in}}{\textbf{Object / recipe}} & \multicolumn{4}{>{\raggedright\arraybackslash}p{1.40864in}}{\textbf{Quantity}} & \multicolumn{4}{>{\raggedright\arraybackslash}p{1.40864in}}{\textbf{L0}} & \multicolumn{4}{>{\raggedright\arraybackslash}p{1.40864in}}{\textbf{C1 (0.494)}} & \multicolumn{4}{>{\raggedright\arraybackslash}p{1.40864in}}{\textbf{C2 (0.2)}} & \multicolumn{4}{>{\raggedright\arraybackslash}p{1.40864in}}{\textbf{C3 (0.8)}} \\
\multicolumn{4}{>{\raggedright\arraybackslash}p{1.40864in}}{Kepler-442b; scaled\_solar\_shared} & \multicolumn{4}{>{\raggedright\arraybackslash}p{1.40864in}}{Molar Mg/Si} & \multicolumn{4}{>{\raggedright\arraybackslash}p{1.40864in}}{1.023} & \multicolumn{4}{>{\raggedright\arraybackslash}p{1.40864in}}{1.023$^{d}$} & \multicolumn{4}{>{\raggedright\arraybackslash}p{1.40864in}}{1.023$^{d}$} & \multicolumn{4}{>{\raggedright\arraybackslash}p{1.40864in}}{1.023$^{d}$} \\
\multicolumn{4}{>{\raggedright\arraybackslash}p{1.40864in}}{} & \multicolumn{4}{>{\raggedright\arraybackslash}p{1.40864in}}{$R_{\rm lith}$} & \multicolumn{4}{>{\raggedright\arraybackslash}p{1.40864in}}{1.032} & \multicolumn{4}{>{\raggedright\arraybackslash}p{1.40864in}}{1.035} & \multicolumn{4}{>{\raggedright\arraybackslash}p{1.40864in}}{0.808} & \multicolumn{4}{>{\raggedright\arraybackslash}p{1.40864in}}{1.364} \\
\multicolumn{4}{>{\raggedright\arraybackslash}p{1.40864in}}{} & \multicolumn{4}{>{\raggedright\arraybackslash}p{1.40864in}}{CMF} & \multicolumn{4}{>{\raggedright\arraybackslash}p{1.40864in}}{0.463} & \multicolumn{4}{>{\raggedright\arraybackslash}p{1.40864in}}{0.202} & \multicolumn{4}{>{\raggedright\arraybackslash}p{1.40864in}}{0.270} & \multicolumn{4}{>{\raggedright\arraybackslash}p{1.40864in}}{0.108} \\
\enddata
\tablecomments{All quantities are conditional model outputs. A missing cell denotes information absent from this compact compilation or an undefined diagnostic; it never denotes zero. Superscript $d$ identifies closed-form derivation from printed inputs. The machine-readable master retains per-cell provenance, source precision, and original caveats.}
\end{deluxetable*}
\end{longrotatetable}
\pdfpageattr{/Rotate 0}

%% file: tables/integrated_04.tex
\clearpage
\begin{longrotatetable}
\pdfpageattr{/Rotate 90}
\setlength{\tabcolsep}{3pt}
\startlongtable
\begin{deluxetable*}{p{0.28989in}p{0.28989in}p{0.28989in}p{0.28989in}p{0.28989in}p{0.28989in}p{0.28989in}p{0.28989in}p{0.28989in}p{0.28989in}p{0.28989in}p{0.28989in}p{0.28989in}p{0.28989in}p{0.28989in}p{0.28989in}p{0.28989in}p{0.28989in}p{0.28989in}p{0.28989in}p{0.28989in}p{0.28989in}p{0.28989in}p{0.28989in}}
\let\endtabular\aasModernEndTabular
\tabletypesize{\footnotesize}
\tablewidth{0pt}
\tablecolumns{24}
\tablecaption{Core geometry, surface-equatorial fields and pressure balance for $\eta_B=1$. Each quantity is compared side by side under L0/A0, L0/F1, P/A0, C1/A0 and C1/F1. P is the common nominal P1--P3 result. Derived pressure columns use the branch-invariant baseline external pressure, with source rounding explicitly retained.\label{tab:capacity-integrated}}
\tablehead{\multicolumn{24}{c}{Structural branch and field law: side-by-side quantities (branch/law groups identified at each panel)}}
\startdata
\multicolumn{24}{>{\raggedright\arraybackslash}p{8.86698in}}{\textbf{(a) Nominal branch / law comparison}} \\
\hline
\multicolumn{4}{>{\raggedright\arraybackslash}p{1.40864in}}{\textbf{Object}} & \multicolumn{5}{>{\raggedright\arraybackslash}p{1.78156in}}{\textbf{Quantity / unit}} & \multicolumn{3}{>{\raggedright\arraybackslash}p{1.03573in}}{\textbf{L0/A0}} & \multicolumn{3}{>{\raggedright\arraybackslash}p{1.03573in}}{\textbf{L0/F1}} & \multicolumn{3}{>{\raggedright\arraybackslash}p{1.03573in}}{\textbf{P/A0}} & \multicolumn{3}{>{\raggedright\arraybackslash}p{1.03573in}}{\textbf{C1/A0}} & \multicolumn{3}{>{\raggedright\arraybackslash}p{1.03573in}}{\textbf{C1/F1}} \\
\multicolumn{4}{>{\raggedright\arraybackslash}p{1.40864in}}{Kepler-442b} & \multicolumn{5}{>{\raggedright\arraybackslash}p{1.78156in}}{CMF} & \multicolumn{3}{>{\raggedright\arraybackslash}p{1.03573in}}{0.463} & \multicolumn{3}{>{\raggedright\arraybackslash}p{1.03573in}}{0.463} & \multicolumn{3}{>{\raggedright\arraybackslash}p{1.03573in}}{0.463} & \multicolumn{3}{>{\raggedright\arraybackslash}p{1.03573in}}{0.202} & \multicolumn{3}{>{\raggedright\arraybackslash}p{1.03573in}}{0.202} \\
\multicolumn{4}{>{\raggedright\arraybackslash}p{1.40864in}}{Kepler-442b} & \multicolumn{5}{>{\raggedright\arraybackslash}p{1.78156in}}{$R_c$ (km)} & \multicolumn{3}{>{\raggedright\arraybackslash}p{1.03573in}}{5126} & \multicolumn{3}{>{\raggedright\arraybackslash}p{1.03573in}}{5126} & \multicolumn{3}{>{\raggedright\arraybackslash}p{1.03573in}}{5174} & \multicolumn{3}{>{\raggedright\arraybackslash}p{1.03573in}}{3925} & \multicolumn{3}{>{\raggedright\arraybackslash}p{1.03573in}}{3925} \\
\enddata
\tablecomments{All quantities are conditional model outputs. A missing cell denotes information absent from this compact compilation or an undefined diagnostic; it never denotes zero. Superscript $d$ identifies closed-form derivation from printed inputs. The machine-readable master retains per-cell provenance, source precision, and original caveats.}
\end{deluxetable*}
\end{longrotatetable}
\pdfpageattr{/Rotate 0}

%% file: tables/integrated_05.tex
\clearpage
\begin{longrotatetable}
\pdfpageattr{/Rotate 90}
\setlength{\tabcolsep}{3pt}
\startlongtable
\begin{deluxetable*}{p{0.28989in}p{0.28989in}p{0.28989in}p{0.28989in}p{0.28989in}p{0.28989in}p{0.28989in}p{0.28989in}p{0.28989in}p{0.28989in}p{0.28989in}p{0.28989in}p{0.28989in}p{0.28989in}p{0.28989in}p{0.28989in}p{0.28989in}p{0.28989in}p{0.28989in}p{0.28989in}p{0.28989in}p{0.28989in}p{0.28989in}p{0.28989in}}
\let\endtabular\aasModernEndTabular
\tabletypesize{\footnotesize}
\tablewidth{0pt}
\tablecolumns{24}
\tablecaption{Atmospheric-boundary clearance and conditional geometry across structural branches and field laws. Unless stated otherwise $\eta_B=1$; the generic grid uses six fixed $\xi=R_{atm}/R_p$ values. Counts use $N_{clear}/N_V$, with structural rejections excluded from $N_V$. These are scenario-clearance fractions, not survival or dynamo-on probabilities.\label{tab:clearance-integrated}}
\tablehead{\multicolumn{24}{c}{Atmospheric boundaries: side-by-side scenario summaries (branch/law groups identified at each panel)}}
\startdata
\multicolumn{24}{>{\raggedright\arraybackslash}p{8.86698in}}{\textbf{(a) Six-boundary grid: every branch and law remains side by side}} \\
\hline
\multicolumn{3}{>{\raggedright\arraybackslash}p{1.03573in}}{\textbf{Object}} & \multicolumn{3}{>{\raggedright\arraybackslash}p{1.03573in}}{\textbf{Quantity / boundary}} & \multicolumn{3}{>{\raggedright\arraybackslash}p{1.03573in}}{\textbf{L0/A0}} & \multicolumn{3}{>{\raggedright\arraybackslash}p{1.03573in}}{\textbf{P2/A0}} & \multicolumn{3}{>{\raggedright\arraybackslash}p{1.03573in}}{\textbf{P3/A0}} & \multicolumn{3}{>{\raggedright\arraybackslash}p{1.03573in}}{\textbf{C1/A0}} & \multicolumn{3}{>{\raggedright\arraybackslash}p{1.03573in}}{\textbf{L0/F1}} & \multicolumn{3}{>{\raggedright\arraybackslash}p{1.03573in}}{\textbf{C1/F1}} \\
\multicolumn{3}{>{\raggedright\arraybackslash}p{1.03573in}}{Kepler-442b} & \multicolumn{3}{>{\raggedright\arraybackslash}p{1.03573in}}{$f_{sh}$; $\xi=1.01$} & \multicolumn{3}{>{\raggedright\arraybackslash}p{1.03573in}}{1.0000} & \multicolumn{3}{>{\raggedright\arraybackslash}p{1.03573in}}{\nodata} & \multicolumn{3}{>{\raggedright\arraybackslash}p{1.03573in}}{\nodata} & \multicolumn{3}{>{\raggedright\arraybackslash}p{1.03573in}}{1.0000} & \multicolumn{3}{>{\raggedright\arraybackslash}p{1.03573in}}{\nodata} & \multicolumn{3}{>{\raggedright\arraybackslash}p{1.03573in}}{\nodata} \\
\multicolumn{3}{>{\raggedright\arraybackslash}p{1.03573in}}{Kepler-442b} & \multicolumn{3}{>{\raggedright\arraybackslash}p{1.03573in}}{$f_{sh}$; $\xi=1.05$} & \multicolumn{3}{>{\raggedright\arraybackslash}p{1.03573in}}{1.0000} & \multicolumn{3}{>{\raggedright\arraybackslash}p{1.03573in}}{\nodata} & \multicolumn{3}{>{\raggedright\arraybackslash}p{1.03573in}}{\nodata} & \multicolumn{3}{>{\raggedright\arraybackslash}p{1.03573in}}{1.0000} & \multicolumn{3}{>{\raggedright\arraybackslash}p{1.03573in}}{\nodata} & \multicolumn{3}{>{\raggedright\arraybackslash}p{1.03573in}}{\nodata} \\
\enddata
\tablecomments{All quantities are conditional model outputs. A missing cell denotes information absent from this compact compilation or an undefined diagnostic; it never denotes zero. Superscript $d$ identifies closed-form derivation from printed inputs. The machine-readable master retains per-cell provenance, source precision, and original caveats.}
\end{deluxetable*}
\end{longrotatetable}
\pdfpageattr{/Rotate 0}

%% file: references.bib
@article{Akeson2013,
  author = {Akeson, R. L. and Chen, X. and Ciardi, D. and others},
  title = {The NASA Exoplanet Archive: Data and Tools for Exoplanet Research},
  journal = {Publ. Astron. Soc. Pac.}, year = {2013}, volume = {125}, pages = {989--999},
  doi = {10.1086/672273}
}

@misc{AAS2026,
  author = {{American Astronomical Society}},
  title = {Author Guidelines for Use of AI and LLMs in Manuscript Preparation},
  year = {2026},
  month = {September},
  day = {9},
  howpublished = {AAS Journals},
  url = {https://journals.aas.org/author-llm-guidelines}
}

@misc{NASAArchive2026,
  author = {{NASA Exoplanet Science Institute}},
  title = {NASA Exoplanet Archive},
  year = {2026},
  howpublished = {California Institute of Technology},
  note = {Accessed 11 August 2026},
  url = {https://exoplanetarchive.ipac.caltech.edu/}
}

@article{AngladaEscude2016,
  author = {Anglada-Escud\'e, G. and Amado, P. J. and Barnes, J. and others},
  title = {A terrestrial planet candidate in a temperate orbit around Proxima Centauri},
  journal = {Nature}, year = {2016}, volume = {536}, pages = {437--440},
  doi = {10.1038/nature19106}
}

@article{Baumeister2025,
  author = {Baumeister, P. and Miozzi, F. and Guimond, C. M. and others},
  title = {Fundamentals of Interior Modelling and Challenges in the Interpretation of Observed Rocky Exoplanets},
  journal = {Space Sci. Rev.}, year = {2025}, volume = {221}, pages = {123},
  doi = {10.1007/s11214-025-01248-5}
}

@article{Brain2024,
  author = {Brain, D. A. and Kao, M. M. and O'Rourke, J. G.},
  title = {Exoplanet Magnetic Fields},
  journal = {Rev. Mineral. Geochem.}, year = {2024}, volume = {90}, pages = {375--410},
  doi = {10.2138/rmg.2024.90.11}
}

@article{Cadieux2024,
  author = {Cadieux, C. and Plotnykov, M. and Doyon, R. and others},
  title = {New Mass and Radius Constraints on the LHS 1140 Planets: LHS 1140 b Is Either a Temperate Mini-Neptune or a Water World},
  journal = {Astrophys. J. Lett.}, year = {2024}, volume = {960}, pages = {L3},
  doi = {10.3847/2041-8213/ad1691}
}

@article{Damiano2024,
  author = {Damiano, M. and Bello-Arufe, A. and Yang, J. and Hu, R.},
  title = {LHS 1140 b Is a Potentially Habitable Water World},
  journal = {Astrophys. J. Lett.}, year = {2024}, volume = {968}, pages = {L22},
  doi = {10.3847/2041-8213/ad5204}
}

@article{Christensen2010,
  author = {Christensen, U. R.}, title = {Dynamo Scaling Laws and Applications to the Planets},
  journal = {Space Sci. Rev.}, year = {2010}, volume = {152}, pages = {565--590},
  doi = {10.1007/s11214-009-9553-2}
}

@article{Dorn2017AbundanceProxies,
  author = {Dorn, C. and Hinkel, N. R. and Venturini, J.},
  title = {Bayesian analysis of interiors of HD 219134 b, Kepler-10 b, Kepler-93 b, CoRoT-7 b, 55 Cnc e, and HD 97658 b using stellar abundance proxies},
  journal = {Astron. Astrophys.}, year = {2017}, volume = {597}, pages = {A38},
  doi = {10.1051/0004-6361/201628749}
}

@article{Feng2017,
  author = {Feng, F. and Tuomi, M. and Jones, H. R. A. and others},
  title = {Color Difference Makes a Difference: Four Planet Candidates around Tau Ceti},
  journal = {Astron. J.}, year = {2017}, volume = {154}, pages = {135},
  doi = {10.3847/1538-3881/aa83b4}
}

@article{Figueira2025,
  author = {Figueira, P. and Faria, J. P. and Silva, A. M. and others},
  title = {A Comprehensive Study on Radial Velocity Signals Using ESPRESSO: Pushing Precision to the 10 cm/s Level},
  journal = {Astron. Astrophys.}, year = {2025}, volume = {700}, pages = {A174},
  doi = {10.1051/0004-6361/202553869}
}

@article{Garraffo2016,
  author = {Garraffo, C. and Drake, J. J. and Cohen, O.},
  title = {The Space Weather of Proxima Centauri b}, journal = {Astrophys. J. Lett.},
  year = {2016}, volume = {833}, pages = {L4}, doi = {10.3847/2041-8205/833/1/L4}
}

@article{Garraffo2017,
  author = {Garraffo, C. and Drake, J. J. and Cohen, O. and Alvarado-G\'omez, J. D. and Moschou, S. P.},
  title = {The Threatening Magnetic and Plasma Environment of the TRAPPIST-1 Planets},
  journal = {Astrophys. J. Lett.}, year = {2017}, volume = {843}, pages = {L33},
  doi = {10.3847/2041-8213/aa79ed}
}

@article{Garraffo2022,
  author = {Garraffo, C. and Alvarado-G\'omez, J. D. and Cohen, O. and Drake, J. J.},
  title = {Revisiting the space weather environment of Proxima Centauri b},
  journal = {Astrophys. J. Lett.}, year = {2022}, volume = {941}, pages = {L8},
  doi = {10.3847/2041-8213/aca487}
}

@article{Gillmann2024,
  author = {Gillmann, C. and Hakim, K. and Louren\c{c}o, D. L. and Quanz, S. P. and Sossi, P. A.},
  title = {Interior Controls on the Habitability of Rocky Planets},
  journal = {Space Sci. Technol.}, year = {2024}, volume = {4}, pages = {0075},
  doi = {10.34133/space.0075}
}

@article{Hinkel2014,
  author = {Hinkel, N. R. and Timmes, F. X. and Young, P. A. and Pagano, M. D. and Turnbull, M. C.},
  title = {Stellar Abundances in the Solar Neighborhood: The Hypatia Catalog},
  journal = {Astron. J.}, year = {2014}, volume = {148}, pages = {54},
  doi = {10.1088/0004-6256/148/3/54}
}

@article{Hinkel2016Comparison,
  author = {Hinkel, N. R. and Young, P. A. and Pagano, M. D. and others},
  title = {A Comparison of Stellar Elemental Abundance Techniques and Measurements},
  journal = {Astrophys. J. Suppl. Ser.}, year = {2016}, volume = {226}, pages = {4},
  doi = {10.3847/0067-0049/226/1/4}
}

@article{HinkelUnterborn2018,
  author = {Hinkel, N. R. and Unterborn, C. T.},
  title = {The Star--Planet Connection. I. Using Stellar Composition to Observationally Constrain Planetary Mineralogy for the 10 Closest Stars},
  journal = {Astrophys. J.}, year = {2018}, volume = {853}, pages = {83},
  doi = {10.3847/1538-4357/aaa5b4}
}

@article{Kivelson2002,
  author = {Kivelson, M. G. and Khurana, K. K. and Volwerk, M.},
  title = {The Permanent and Inductive Magnetic Moments of Ganymede},
  journal = {Icarus}, year = {2002}, volume = {157}, pages = {507--522},
  doi = {10.1006/icar.2002.6834}
}

@article{Li2025,
  author = {Li, Y. and Huber, D. and Ong, J. M. J. and others},
  title = {K-Dwarf Radius Inflation and a 10 Gyr Spin-down Clock Unveiled through Asteroseismology of HD 219134 from the Keck Planet Finder},
  journal = {Astrophys. J.}, year = {2025}, volume = {984}, pages = {125},
  doi = {10.3847/1538-4357/adc737}
}

@article{Lissauer2013,
  author = {Lissauer, J. J. and Jontof-Hutter, D. and Rowe, J. F. and others},
  title = {All Six Planets Known to Orbit Kepler-11 Have Low Densities},
  journal = {Astrophys. J.}, year = {2013}, volume = {770}, pages = {131},
  doi = {10.1088/0004-637X/770/2/131}
}

@article{LopezMorales2012,
  author = {L\'opez-Morales, M. and G\'omez-P\'erez, N. and Ruedas, T.},
  title = {Magnetic Fields in Earth-like Exoplanets and Implications for Habitability around M-Dwarfs},
  journal = {Orig. Life Evol. Biosph.}, year = {2011}, volume = {41}, pages = {533--537},
  doi = {10.1007/s11084-012-9263-8},
  note = {First published online 3 February 2012; publisher issue citation is 2011}
}

@article{McIntyre2019,
  author = {McIntyre, S. R. N. and Lineweaver, C. H. and Ireland, M. J.},
  title = {Planetary Magnetism as a Parameter in Exoplanet Habitability},
  journal = {Mon. Not. R. Astron. Soc.}, year = {2019}, volume = {485}, pages = {3999--4012},
  doi = {10.1093/mnras/stz667}
}

@article{OlsonChristensen2006,
  author = {Olson, P. and Christensen, U. R.},
  title = {Dipole Moment Scaling for Convection-Driven Planetary Dynamos},
  journal = {Earth Planet. Sci. Lett.}, year = {2006}, volume = {250}, pages = {561--571},
  doi = {10.1016/j.epsl.2006.08.008}
}

@article{PutirkaRarick2019,
  author = {Putirka, K. D. and Rarick, J. C.},
  title = {The Composition and Mineralogy of Rocky Exoplanets: A Survey of More Than 4000 Stars from the Hypatia Catalog},
  journal = {Am. Mineral.}, year = {2019}, volume = {104}, pages = {817--829},
  doi = {10.2138/am-2019-6787}
}

@article{RodriguezMozos2025,
  author = {Rodr\'iguez-Mozos, J. M. and Moya, A.},
  title = {Characterizing Exoplanets for Assessing Their Potential Habitability},
  journal = {Astrophys. J.}, year = {2025}, volume = {987}, pages = {85},
  doi = {10.3847/1538-4357/adddbf}
}

@article{Seager2007,
  author = {Seager, S. and Kuchner, M. and Hier-Majumder, C. A. and Militzer, B.},
  title = {Mass--Radius Relationships for Solid Exoplanets},
  journal = {Astrophys. J.}, year = {2007}, volume = {669}, pages = {1279--1297},
  doi = {10.1086/521346}
}

@incollection{SotinJacksonSeager2010,
  author = {Sotin, C. and Jackson, J. M. and Seager, S.}, title = {Terrestrial Planet Interiors},
  booktitle = {Exoplanets}, editor = {Seager, S.}, publisher = {University of Arizona Press},
  address = {Tucson, AZ, USA}, year = {2010}, pages = {375--395}
}

@article{Stevenson2003,
  author = {Stevenson, D. J.}, title = {Planetary Magnetic Fields},
  journal = {Earth Planet. Sci. Lett.}, year = {2003}, volume = {208}, pages = {1--11},
  doi = {10.1016/S0012-821X(02)01126-3}
}

@article{Agol2021,
  author = {Agol, E. and Dorn, C. and Grimm, S. L. and others},
  title = {Refining the Transit-Timing and Photometric Analysis of TRAPPIST-1: Masses, Radii, Densities, Dynamics, and Ephemerides},
  journal = {Planet. Sci. J.}, year = {2021}, volume = {2}, pages = {1},
  doi = {10.3847/PSJ/abd022}
}

@article{Torres2015,
  author = {Torres, G. and Kipping, D. M. and Fressin, F. and others},
  title = {Validation of Twelve Small Kepler Transiting Planets in the Habitable Zone},
  journal = {Astrophys. J.}, year = {2015}, volume = {800}, pages = {99},
  doi = {10.1088/0004-637X/800/2/99}
}

@article{Unterborn2016,
  author = {Unterborn, C. T. and Dismukes, E. E. and Panero, W. R.},
  title = {Scaling the Earth: A Sensitivity Analysis of Terrestrial Exoplanetary Interior Models},
  journal = {Astrophys. J.}, year = {2016}, volume = {819}, pages = {32},
  doi = {10.3847/0004-637X/819/1/32}
}

@article{Ribas2016Proxima,
  author = {Ribas, I. and Bolmont, E. and Selsis, F. and Reiners, A. and Leconte, J. and Raymond, S. N. and Engle, S. G. and Guinan, E. F. and Morin, J. and Turbet, M. and Forget, F. and Anglada-Escud\'e, G.},
  title = {The Habitability of Proxima Centauri b. I. Irradiation, Rotation and Volatile Inventory from Formation to the Present},
  journal = {Astron. Astrophys.}, year = {2016}, volume = {596}, pages = {A111},
  doi = {10.1051/0004-6361/201629576}
}

@article{Lee2021ProximaExosphere,
  author = {Lee, Y. and Dong, C. and Tenishev, V.},
  title = {Exosphere Modeling of Proxima b: A Case Study of Photochemical Escape with a Venus-like Atmosphere},
  journal = {Astrophys. J.}, year = {2021}, volume = {923}, pages = {190},
  doi = {10.3847/1538-4357/ac26bb}
}

@article{VanLooveren2024,
  author = {Van Looveren, G. and G{\"u}del, M. and Boro Saikia, S. and Kislyakova, K. G.},
  title = {Airy Worlds or Barren Rocks? On the Survivability of Secondary Atmospheres around the TRAPPIST-1 Planets},
  journal = {Astron. Astrophys.}, year = {2024}, volume = {683}, pages = {A153},
  doi = {10.1051/0004-6361/202348079}
}

@article{Kubyshkina2018HD219134,
  author = {Kubyshkina, D. and Fossati, L. and Erkaev, N. V. and Johnstone, C. P. and Cubillos, P. E. and Kislyakova, K. G. and Lammer, H. and Lendl, M. and Odert, P.},
  title = {Grid of Upper Atmosphere Models for 1--40 $M_{\oplus}$ Planets: Application to CoRoT-7 b and HD 219134 b,c},
  journal = {Astron. Astrophys.}, year = {2018}, volume = {619}, pages = {A151},
  doi = {10.1051/0004-6361/201833737}
}

@article{Kubyshkina2019Kepler11,
  author = {Kubyshkina, D. and Fossati, L. and Mustill, A. J. and Cubillos, P. E. and Davies, M. B. and Erkaev, N. V. and Johnstone, C. P. and Kislyakova, K. G. and Lammer, H. and Lendl, M. and Odert, P.},
  title = {The Kepler-11 System: Evolution of the Stellar High-Energy Emission and Initial Planetary Atmospheric Mass Fractions},
  journal = {Astron. Astrophys.}, year = {2019}, volume = {632}, pages = {A65},
  doi = {10.1051/0004-6361/201936581}
}

@article{Kubyshkina2026UpperAtmosphere,
  author = {Kubyshkina, D. and Way, M. J. and Dandouras, I. and others},
  title = {Upper Atmosphere Dynamics and Drivers of Volatiles Loss from Terrestrial-Type (Exo)Planets},
  journal = {Space Sci. Rev.}, year = {2026}, volume = {222}, pages = {28},
  doi = {10.1007/s11214-026-01283-w}
}

@article{NicholsMilan2016,
  author = {Nichols, J. D. and Milan, S. E.},
  title = {Stellar Wind--Magnetosphere Interaction at Exoplanets: Computations of Auroral Radio Powers},
  journal = {Mon. Not. R. Astron. Soc.}, year = {2016}, volume = {461}, pages = {2353--2366},
  doi = {10.1093/mnras/stw1430}
}

@article{Vidotto2013,
  author = {Vidotto, A. A. and Jardine, M. and Morin, J. and Donati, J.-F. and Lang, P. and Russell, A. J. B.},
  title = {Effects of M Dwarf Magnetic Fields on Potentially Habitable Planets},
  journal = {Astron. Astrophys.}, year = {2013}, volume = {557}, pages = {A67},
  doi = {10.1051/0004-6361/201321504}
}

@article{Gunell2018,
  author = {Gunell, H. and Maggiolo, R. and Nilsson, H. and Stenberg Wieser, G. and Slapak, R. and Lindkvist, J. and Hamrin, M. and De Keyser, J.},
  title = {Why an Intrinsic Magnetic Field Does Not Protect a Planet against Atmospheric Escape},
  journal = {Astron. Astrophys.}, year = {2018}, volume = {614}, pages = {L3},
  doi = {10.1051/0004-6361/201832934}
}

@article{Dong2018TRAPPIST,
  author = {Dong, C. and Jin, M. and Lingam, M. and Airapetian, V. S. and Ma, Y. and van der Holst, B.},
  title = {Atmospheric Escape from the TRAPPIST-1 Planets and Implications for Habitability},
  journal = {Proc. Natl. Acad. Sci. USA}, year = {2018}, volume = {115}, pages = {260--265},
  doi = {10.1073/pnas.1708010115}
}

@article{Saur2013,
  author = {Saur, J. and Grambusch, T. and Duling, S. and Neubauer, F. M. and Simon, S.},
  title = {Magnetic Energy Fluxes in Sub-Alfv\'enic Planet--Star and Moon--Planet Interactions},
  journal = {Astron. Astrophys.}, year = {2013}, volume = {552}, pages = {A119},
  doi = {10.1051/0004-6361/201118179}
}

@article{GarciaSage2017,
  author = {Garcia-Sage, K. and Glocer, A. and Drake, J. J. and Gronoff, G. and Cohen, O.},
  title = {On the Magnetic Protection of the Atmosphere of Proxima Centauri b},
  journal = {Astrophys. J. Lett.}, year = {2017}, volume = {844}, pages = {L13},
  doi = {10.3847/2041-8213/aa7eca}
}

@article{Lherm2026,
  author = {Lherm, Victor and Nakajima, Miki and Blackman, Eric G.},
  title = {Magnetic Evolution of Super-Earth Exoplanets with a Basal Magma Ocean},
  journal = {J. Geophys. Res. Planets},
  year = {2026},
  volume = {131},
  pages = {e2025JE009447},
  doi = {10.1029/2025JE009447}
}

@article{ElekesVidotto2026,
  author = {Elekes, Filip and Vidotto, Aline A.},
  title = {Radio Emission from Close-in Exoplanets: Can We Extend the Radio-Magnetic Scaling Law to the Sub-Alfv\'enic Stellar Wind Regime?},
  journal = {Astron. Astrophys.},
  year = {2026},
  volume = {712},
  pages = {A203},
  doi = {10.1051/0004-6361/202660248},
  eprint = {2607.07704},
  archiveprefix = {arXiv}
}

@article{Revilla2026,
  author = {Revilla, D. and Amado, P. J. and Luque, R. and others},
  title = {Constraining an Exoplanet's Magnetic Field Using Star--Planet Interactions},
  journal = {Science},
  year = {2026},
  volume = {393},
  number = {6809},
  pages = {403--407},
  doi = {10.1126/science.adv3075}
}

@article{Presa2026,
  author = {Presa, Andr\'es and Vidotto, Aline A. and Elekes, Filip},
  title = {Star--Planet Magnetic Interactions in Photoevaporating Exoplanets: Enhanced Power Due to Atmospheric Escape},
  journal = {Mon. Not. R. Astron. Soc.},
  year = {2026},
  volume = {549},
  pages = {stag1081},
  doi = {10.1093/mnras/stag1081},
  number = {4}
}

@article{Strugarek2025Detecting,
  author = {Strugarek, A. and Berdyugina, S. V. and Bourrier, V. and others},
  title = {Detecting and Characterising the Magnetic Field of Exoplanets},
  journal = {arXiv e-prints},
  year = {2025},
  pages = {arXiv:2507.02010},
  eprint = {2507.02010},
  archivePrefix = {arXiv},
  primaryClass = {astro-ph.IM}
}

@article{Brown2026,
  author = {Brown, E. L. and Jeffers, S. V. and Marsden, S. C. and others},
  title = {RedDots: Magnetic Field of the Nearby Active M Dwarf GJ 729, and a Search for Companions},
  journal = {Mon. Not. R. Astron. Soc.},
  year = {2026},
  volume = {550},
  pages = {stag1294},
  doi = {10.1093/mnras/stag1294},
  number = {3}
}

@article{Segura2026,
  author = {Segura, Ant\'igona and G\"udel, Manuel and Herbst, Konstantin and Nandy, Dibyendu and Paul, Arghyadeep and Estrela, Raissa and Youngblood, Allison},
  title = {Stellar Impact on Exoplanetary Atmospheric Evolution and Habitability},
  journal = {arXiv e-prints},
  year = {2026},
  pages = {arXiv:2607.27531},
  eprint = {2607.27531},
  archivePrefix = {arXiv},
  primaryClass = {astro-ph.EP}
}

@article{Vidotto2019,
  author = {Vidotto, A. A. and Feeney, N. and Groh, J. H.},
  title = {Can We Detect Aurora in Exoplanets Orbiting M Dwarfs?},
  journal = {Mon. Not. R. Astron. Soc.}, year = {2019}, volume = {488}, number = {1}, pages = {633--644},
  doi = {10.1093/mnras/stz1696}
}

@article{Helton2006,
  author = {Helton, J. C. and Johnson, J. D. and Sallaberry, C. J. and Storlie, C. B.},
  title = {Survey of Sampling-Based Methods for Uncertainty and Sensitivity Analysis},
  journal = {Reliab. Eng. Syst. Saf.}, year = {2006}, volume = {91}, number = {10--11}, pages = {1175--1209},
  doi = {10.1016/j.ress.2005.11.017}
}

@article{Spearman1904,
  author = {Spearman, C.},
  title = {The Proof and Measurement of Association between Two Things},
  journal = {Am. J. Psychol.}, year = {1904}, volume = {15}, number = {1}, pages = {72--101},
  doi = {10.2307/1412159}
}

@article{Gaidos2010,
  author = {Gaidos, E. and Conrad, C. P. and Manga, M. and Hernlund, J.},
  title = {Thermodynamic Limits on Magnetodynamos in Rocky Exoplanets},
  journal = {Astrophys. J.}, year = {2010}, volume = {718}, pages = {596--609},
  doi = {10.1088/0004-637X/718/2/596}
}

@article{DriscollOlson2011,
  author = {Driscoll, P. and Olson, P.},
  title = {Optimal Dynamos in the Cores of Terrestrial Exoplanets: Magnetic Field Generation and Detectability},
  journal = {Icarus}, year = {2011}, volume = {213}, pages = {12--23},
  doi = {10.1016/j.icarus.2011.02.010}
}

@article{Zuluaga2013,
  author = {Zuluaga, J. I. and Bustamante, S. and Cuartas, P. A. and Hoyos, J. H.},
  title = {The Influence of Thermal Evolution in the Magnetic Protection of Terrestrial Planets},
  journal = {Astrophys. J.}, year = {2013}, volume = {770}, pages = {23},
  doi = {10.1088/0004-637X/770/1/23}
}

@article{ZengSasselov2013,
  author = {Zeng, L. and Sasselov, D. D.},
  title = {A Detailed Model Grid for Solid Planets from 0.1 through 100 Earth Masses},
  journal = {Publ. Astron. Soc. Pac.}, year = {2013}, volume = {125}, pages = {227--239},
  doi = {10.1086/669163}
}

@article{Suissa2018,
  author = {Suissa, G. and Chen, J. and Kipping, D.},
  title = {A {HARDCORE} Model for Constraining an Exoplanet's Core Size},
  journal = {Mon. Not. R. Astron. Soc.}, year = {2018}, volume = {476}, pages = {2613--2620},
  doi = {10.1093/mnras/sty381}
}

@incollection{Laneuville2020,
  author = {Laneuville, M. and Dong, C. and O'Rourke, J. G. and Schneider, A. C.},
  title = {Magnetic Fields on Rocky Planets},
  booktitle = {Planetary Diversity: Rocky Planet Processes and Their Observational Signatures},
  editor = {Tasker, E. J. and Unterborn, C. and Laneuville, M. and Fujii, Y. and Desch, S. J. and Hartnett, H. E.},
  publisher = {IOP Publishing}, address = {Bristol, UK}, year = {2020},
  chapter = {3}, pages = {3-1--3-47}, doi = {10.1088/2514-3433/abb4d9ch3}
}

@article{RodriguezMozosMoya2022,
  author = {Rodr\'iguez-Mozos, J. M. and Moya, A.},
  title = {Internal Structures and Magnetic Moments of Rocky Planets: Application to the First Exoplanets Discovered by {TESS}},
  journal = {Astron. Astrophys.}, year = {2022}, volume = {661}, pages = {A101},
  doi = {10.1051/0004-6361/202142781}
}

@article{Christensen2009Flux,
  author = {Christensen, U. R. and Holzwarth, V. and Reiners, A.},
  title = {Energy flux determines magnetic field strength of planets and stars},
  journal = {Nature}, year = {2009}, volume = {457}, number = {7226},
  pages = {167--169}, doi = {10.1038/nature07626}
}

@article{ChristensenAubert2006,
  author = {Christensen, U. R. and Aubert, J.},
  title = {Scaling properties of convection-driven dynamos in rotating spherical shells and application to planetary magnetic fields},
  journal = {Geophys. J. Int.}, year = {2006}, volume = {166}, number = {1},
  pages = {97--114}, doi = {10.1111/j.1365-246X.2006.03009.x}
}

@incollection{Kopparapu2020Habitability,
  author = {Kopparapu, R. K. and Wolf, E. T. and Meadows, V. S.},
  title = {Characterizing Exoplanet Habitability},
  booktitle = {Planetary Astrobiology},
  editor = {Meadows, V. S. and Arney, G. N. and Schmidt, B. E. and Des Marais, D. J.},
  publisher = {University of Arizona Press},
  address = {Tucson, AZ},
  year = {2020},
  chapter = {17},
  pages = {449--476},
  doi = {10.2458/azu_uapress_9780816540068-ch17},
  eprint = {1911.04441},
  archivePrefix = {arXiv},
  primaryClass = {astro-ph.EP}
}

@article{Barnes2015HITE,
  author = {Barnes, R. and Meadows, V. S. and Evans, N.},
  title = {Comparative Habitability of Transiting Exoplanets},
  journal = {Astrophys. J.},
  year = {2015},
  volume = {814},
  number = {2},
  pages = {91},
  doi = {10.1088/0004-637X/814/2/91}
}

@article{VanHoolst2019,
  author = {{Van Hoolst}, T. and Noack, L. and Rivoldini, A.},
  title = {Exoplanet Interiors and Habitability},
  journal = {Adv. Phys. X},
  year = {2019},
  volume = {4},
  number = {1},
  pages = {1630316},
  doi = {10.1080/23746149.2019.1630316}
}

@article{Jiang2024,
  author = {Jiang, J. H. and Rosen, P. E. and Liu, C. X. and Wen, Q. and Chen, Y.},
  title = {Analysis of Habitability and Stellar Habitable Zones from Observed Exoplanets},
  journal = {Galaxies},
  year = {2024},
  volume = {12},
  number = {6},
  pages = {86},
  doi = {10.3390/galaxies12060086}
}

@article{Hall2023PHZ,
  author = {Hall, C. and Stancil, P. C. and Terry, J. P. and Ellison, C. K.},
  title = {A New Definition of Exoplanet Habitability: Introducing the Photosynthetic Habitable Zone},
  journal = {Astrophys. J. Lett.},
  year = {2023},
  volume = {948},
  number = {2},
  pages = {L26},
  doi = {10.3847/2041-8213/acccfb}
}

@article{Hill2023HZCatalog,
  author = {Hill, M. L. and Bott, K. and Dalba, P. A. and Fetherolf, T. and Kane, S. R. and Kopparapu, R. and Li, Z. and Ostberg, C.},
  title = {A Catalog of Habitable Zone Exoplanets},
  journal = {Astron. J.},
  year = {2023},
  volume = {165},
  number = {2},
  pages = {34},
  doi = {10.3847/1538-3881/aca1c0}
}

@article{KiteFord2018,
  author = {Kite, E. S. and Ford, E. B.},
  title = {Habitability of Exoplanet Waterworlds},
  journal = {Astrophys. J.},
  year = {2018},
  volume = {864},
  number = {1},
  pages = {75},
  doi = {10.3847/1538-4357/aad6e0}
}

@article{Spohn2026,
  author = {Spohn, T. and Roberge, A. and Way, M. J. and Duarte, J. C. and Miozzi, F. and Baumeister, P. and Byrne, P. and Lineweaver, C. H.},
  title = {Exo-Geoscience Perspectives Beyond Habitability},
  journal = {Space Sci. Rev.},
  year = {2026},
  volume = {222},
  number = {1},
  pages = {9},
  doi = {10.1007/s11214-026-01265-y}
}

@article{Kasting1993HZ,
  author = {Kasting, J. F. and Whitmire, D. P. and Reynolds, R. T.},
  title = {Habitable Zones around Main Sequence Stars},
  journal = {Icarus},
  year = {1993},
  volume = {101},
  number = {1},
  pages = {108--128},
  doi = {10.1006/icar.1993.1010}
}

@article{Kopparapu2013HZ,
  author = {Kopparapu, R. K. and Ramirez, R. and Kasting, J. F. and Eymet, V. and Robinson, T. D. and Mahadevan, S. and Terrien, R. C. and Domagal-Goldman, S. and Meadows, V. and Deshpande, R.},
  title = {Habitable Zones around Main-sequence Stars: New Estimates},
  journal = {Astrophys. J.},
  year = {2013},
  volume = {765},
  number = {2},
  pages = {131},
  doi = {10.1088/0004-637X/765/2/131}
}

@article{Kopparapu2013Erratum,
  author = {Kopparapu, R. K. and Ramirez, R. and Kasting, J. F. and Eymet, V. and Robinson, T. D. and Mahadevan, S. and Terrien, R. C. and Domagal-Goldman, S. and Meadows, V. and Deshpande, R.},
  title = {Erratum: ``Habitable Zones around Main-sequence Stars: New Estimates'' (2013, {ApJ}, 765, 131)},
  journal = {Astrophys. J.},
  year = {2013},
  volume = {770},
  number = {1},
  pages = {82},
  doi = {10.1088/0004-637X/770/1/82}
}

@article{Kopparapu2014HZ,
  author = {Kopparapu, R. K. and Ramirez, R. M. and SchottelKotte, J. and Kasting, J. F. and Domagal-Goldman, S. and Eymet, V.},
  title = {Habitable Zones around Main-sequence Stars: Dependence on Planetary Mass},
  journal = {Astrophys. J. Lett.},
  year = {2014},
  volume = {787},
  number = {2},
  pages = {L29},
  doi = {10.1088/2041-8205/787/2/L29}
}

@article{Walker1981,
  author = {Walker, J. C. G. and Hays, P. B. and Kasting, J. F.},
  title = {A Negative Feedback Mechanism for the Long-Term Stabilization of Earth's Surface Temperature},
  journal = {J. Geophys. Res.},
  year = {1981},
  volume = {86},
  number = {C10},
  pages = {9776--9782},
  doi = {10.1029/JC086iC10p09776}
}

@article{FoleySmye2018,
  author = {Foley, B. J. and Smye, A. J.},
  title = {Carbon Cycling and Habitability of Earth-Sized Stagnant Lid Planets},
  journal = {Astrobiology},
  year = {2018},
  volume = {18},
  number = {7},
  pages = {873--896},
  doi = {10.1089/ast.2017.1695}
}

@article{LugerBarnes2015,
  author = {Luger, R. and Barnes, R.},
  title = {Extreme Water Loss and Abiotic {O$_2$} Buildup on Planets Throughout the Habitable Zones of {M} Dwarfs},
  journal = {Astrobiology},
  year = {2015},
  volume = {15},
  number = {2},
  pages = {119--143},
  doi = {10.1089/ast.2014.1231}
}

@article{DriscollBarnes2015,
  author = {Driscoll, P. E. and Barnes, R.},
  title = {Tidal Heating of Earth-like Exoplanets around {M} Stars: Thermal, Magnetic, and Orbital Evolutions},
  journal = {Astrobiology},
  year = {2015},
  volume = {15},
  number = {9},
  pages = {739--760},
  doi = {10.1089/ast.2015.1325}
}

@article{BlackmanTarduno2018,
  author = {Blackman, E. G. and Tarduno, J. A.},
  title = {Mass, Energy, and Momentum Capture from Stellar Winds by Magnetized and Unmagnetized Planets: Implications for Atmospheric Erosion and Habitability},
  journal = {Mon. Not. R. Astron. Soc.},
  year = {2018},
  volume = {481},
  number = {4},
  pages = {5146--5155},
  doi = {10.1093/mnras/sty2640}
}

@article{RamstadBarabash2021,
  author = {Ramstad, R. and Barabash, S.},
  title = {Do Intrinsic Magnetic Fields Protect Planetary Atmospheres from Stellar Winds? Lessons from Ion Measurements at {Mars}, {Venus}, and {Earth}},
  journal = {Space Sci. Rev.},
  year = {2021},
  volume = {217},
  number = {2},
  pages = {36},
  doi = {10.1007/s11214-021-00791-1}
}
